%% file: main.tex
\documentclass[aps,prc,twocolumn,superscriptaddress,nofootinbib,floatfix]{revtex4-2}
\input{style}

\newcommand{\Ju}{J^\mu}

\newcommand{\Del}{\Delta}
\newcommand{\Dop}{\mathcal{D}}
\newcommand{\taun}{\tau_n}
\newcommand{\Ds}{D_s}

\begin{document}

\title{M\"uller--Israel--Stewart versus Langevin description of charm-quark
transport in an expanding quark--gluon plasma}
\author{Ruwen Schulz}
\email{rschulz@physi.uni-heidelberg.de}
\affiliation{Physikalisches Institut, Universität Heidelberg, 69120 Heidelberg, Germany}
\author{Federica Capellino}
\email{f.capellino@gsi.de}
\affiliation{GSI Helmholtzzentrum für Schwerionenforschung,
Planckstrasse 1,  64291 Darmstadt, Germany}
\author{Silvia Masciocchi}
\email{s.masciocchi@gsi.de}
\affiliation{Physikalisches Institut, Universität Heidelberg, 69120 Heidelberg, Germany}
\affiliation{GSI Helmholtzzentrum für Schwerionenforschung,
Planckstrasse 1,  64291 Darmstadt, Germany}

\date{\today}

\begin{abstract}
Heavy quarks are sensitive probes of the quark--gluon plasma (QGP) created in ultrarelativistic heavy-ion collisions. In the limit of multiple soft scatterings of the heavy quark off the light partons of the medium, its dynamics is described by a Fokker--Planck/Langevin equation. The lowest moments of that equation can be cast into a M\"uller--Israel--Stewart (MIS) hydrodynamic description of the heavy-quark conserved current. The purpose of this paper is twofold. First, we test the internal consistency of the hydrodynamic description for charm quarks on a boost-invariant, radially expanding QGP background for central Pb--Pb collisions.
Second, we compare the kinetic and the hydrodynamic descriptions of charm quarks on the same QGP background during the fluid evolution and for transverse-momentum spectra obtained at freeze-out. We find that the level of agreement depends strongly on the treatment of the out-of-equilibrium distribution function at freeze-out and on the heavy-quark spatial diffusion coefficient $D_sT$.
\end{abstract}

\maketitle

\section{Introduction}\label{sec:intro}
Heavy quarks are among the cleanest probes of the QGP produced in ultrarelativistic heavy-ion collisions. Due to their large mass, $M\gg T$, they are produced far from equilibrium in the initial hard scatterings and their thermalization is mostly due to the interaction with the medium~\cite{MooreTeaney2005,Rapp:2009my,Cao:2018ews,Dong2019}. In addition, the large mass suppresses their thermal production and annihilation, so their number is approximately conserved~\cite{Bodeker:2012gs}. Heavy quarks therefore directly probe the transport properties of the medium, and above all the spatial diffusion coefficient $\Ds$.

In the limit of small momentum transfer per scattering, the momentum diffusion of a heavy quark is described by a Fokker--Planck, or Langevin, equation~\cite{Svetitsky1988,MooreTeaney2005,vanHees:2005wb,Dunkel:2008ngc,Akamatsu2009,Beraudo:2009pe,He:2012df}. Whether this limit applies is itself a dynamical question, and it has been addressed, e.g., in Refs.~\cite{Das2014LangevinBoltzmann,Rajagopal:2025hqs}, from different perspectives. Employing the method of moments, the underlying kinetic theory can be mapped to a second-order MIS hydrodynamic equation~\cite{IsraelStewart1979,Denicol2012}. This technique, which similarly derives diffusion currents for fluids with multiple conserved charges~\cite{Monnai:2010qp,Fotakis:2022usk}, has been applied to establish the MIS equations and transport coefficients for the heavy-quark current~\cite{Capellino2022HQDiffusionFluid, Capellino2023CharmFluidQGP, Capellino2025CharmOutOfEquilibrium}.

The two descriptions are \textit{a priori} not equivalent. The Fokker--Planck equation generates an infinite tower of moments, and the hydrodynamic theory truncates it. They agree only when the higher moments are damped and the gradients are small. In a rapidly expanding QGP it is not clear that both hold everywhere. It is not clear, in particular, that the heavy-quark current on the freeze-out surface, the input to every heavy-hadron spectrum, is reproduced.
For the bulk the same question, when a kinetic description can be matched onto hydrodynamics in a rapidly expanding system, has been answered quantitatively against exact solutions of the Boltzmann equation~\cite{Denicol:2014tha} and in QCD effective kinetic theory~\cite{Kurkela:2018wud,Kurkela:2018vqr}.
For heavy flavor the existing benchmarks compare microscopic transport models with each other and extract diffusion coefficients~\cite{Das2014LangevinBoltzmann,Rapp2018HFTransport,
Xu2019Resolving}. A comparison of the Langevin and the MIS evolution on one realistic background is still missing.

This paper makes that comparison. First we test the hydrodynamic formulation against itself. We estimate how much the higher moments contribute to the heavy-quark dynamics, and how large the out-of-equilibrium parts are against the equilibrium ones. Then we compare the heavy-quark MIS evolution with the Langevin kinetics it is derived from, on a realistic expanding background. Every transport coefficient follows from the Fokker--Planck equation through the matching of \cref{sec:matching}, so that the spatial diffusion coefficient is the only input equal in both descriptions. We use two transport prescriptions, a constant $\Ds T$ and a linear $\Ds T(T)$ fitted to lattice QCD calculations~\cite{Altenkort:2023oms}.

\Cref{sec:theory} derives the MIS description from the Fokker--Planck equation, with all transport coefficients. \Cref{sec:numericalsetup} describes the numerical setup. \Cref{sec:probelimit} characterizes the hydrodynamic evolution. It tests the probe limit, in which the heavy quarks do not act back on the fluid, and shows where the hydrodynamic description can be expected to hold. \Cref{sec:results} compares Langevin and MIS hydrodynamics, and \cref{sec:concl} concludes. The appendices hold the geometry and the moment derivations with the symmetry-reduced equations we solve (\cref{app:geometry,app:matching}), the freeze-out spectrum (\cref{app:spectrum}), the validation of the Langevin code (\cref{app:lang_validation}), the second-moment feedback (\cref{app:closure-operator}), the initialization of the ensemble (\cref{app:pzinit}), the conserved density on the elementary backgrounds (\cref{app:ntau}), and the heavy-quark number, the density and the accumulated diffusion current on the freeze-out surface (\cref{app:fo-surface}).

\section{Theoretical framework}\label{sec:theory}

\subsection{Moment hierarchy}\label{sec:fp-moments}

Following Ref.~\cite{Capellino2022HQDiffusionFluid}, we write the distribution function of the heavy quark as a local-equilibrium part and an out-of-equilibrium correction,
\begin{equation}
\label{eq:f_exp}
f = f_{\rm eq} + \delta f\,,
\end{equation}
where the equilibrium part is given by the Maxwell--J\"uttner distribution in the local rest frame of the fluid,
\begin{equation}
f_{\rm eq}(\mathbf{k}) = \exp\!\left(\alpha - \frac{E_k}{T}\right),
\quad E_k\equiv-u_\mu k^\mu = \sqrt{M^2 + {\bf k}^2}\,,
\label{eq:feq}
\end{equation}
where $T$ is the QGP temperature, \(\alpha \equiv \mu/T\) the reduced heavy-quark chemical potential, $M$ the heavy-quark mass, and $E_k$ the heavy-quark energy in the local rest frame. Every thermodynamic integral below is evaluated at the medium's $T$, and so is every transport coefficient. We consider charm quarks, $M = 1.5$~GeV. As in our previous work, the conserved quantity is the number of heavy quark--antiquark pairs, \(N = (N_Q + N_{\bar{Q}})/2\). The chemical potential $\mu$ is that of one quark, the same for quark and antiquark.
The heavy-quark current is the first moment of the distribution function,
\begin{equation}
J^\mu = \int\!dK\,k^\mu\, f(x,k),\qquad dK\equiv g\,\frac{d^3k}{(2\pi)^3 k^0},
\label{eq:Jmu-def}
\end{equation}
with $k^0=\sqrt{M^2+\mathbf{k}^2}$ and $g$ the number of internal degrees of freedom, and is split into equilibrium and out-of-equilibrium parts as
\begin{equation}
J^\mu = n u^\mu + \nu^\mu,
\label{eq:Jmu-decomp}
\end{equation}
where $n$ is the equilibrium heavy-quark density, $u^\mu$ is the flow velocity of the background fluid, and $\nu^\mu$ is the heavy-quark diffusion current.
The second moment is the spatial rank-2 tensor,
\begin{equation}
M^{\mu\nu}
= \Del^\mu{}_\alpha\Del^\nu{}_\beta
   \int\!dK\,k^\alpha k^\beta\, f,
\label{eq:Mmunu-def}
\end{equation}
which satisfies $u_\mu M^{\mu\nu}=u_\nu M^{\mu\nu}=0$, with $\Delta^{\mu\nu}=g^{\mu\nu}+u^\mu u^\nu$ the transverse projection operator. Its off-equilibrium part decomposes as
\begin{equation}
\delta\mathcal{M}^{\mu\nu}
\equiv M^{\mu\nu} - P_Q\,\Del^{\mu\nu}
= \pi_Q^{\mu\nu} + \Pi_Q\,\Del^{\mu\nu},
\label{eq:shear-bulk-split}
\end{equation}
in direct analogy with the decomposition of the fluid's $T^{\mu\nu}$, where $P_Q$ is the heavy-quark equilibrium pressure, $\Pi_Q$ the heavy-quark bulk viscous scalar and $\pi_Q^{\mu\nu}$ the traceless rank-2 shear tensor.

\subsection{Moment equations and transport coefficients}\label{sec:matching}

The moment equations follow from the Fokker--Planck equation in the local rest frame of the medium,
\begin{equation}
k^\mu\partial_\mu f
= E_k\frac{\partial}{\partial k^i}\!\left(\eta_D\,k^if+\frac{\kappa}{2}\,\frac{\partial f}{\partial k^i}\right),
\label{eq:fp-lrf}
\end{equation}
where $\eta_D$ is the drag coefficient and $\kappa$ the momentum-diffusion coefficient. They are related by the relativistic Einstein relation
\begin{equation}
\eta_D = \frac{\kappa}{2T E_k}\,.
\label{eq:einstein-rel}
\end{equation}
We assume $\kappa$ to be independent of the heavy-quark momentum.
The matching condition
\begin{equation}
    n \equiv -u_\mu J^\mu = n_{\rm eq}(T,\mu)\,,\qquad
    u_\mu\nu^\mu = 0\,,
\end{equation}
fixes $\alpha$, while temperature and fluid velocity are fixed by the Landau matching conditions on the fluid's $T^{\mu\nu}$. By taking the second and third moment of \cref{eq:fp-lrf}, one obtains
(\cref{app:matching}):
\begin{align}
\Del^\mu{}_\alpha\,\nabla_\lambda T_Q^{\lambda\alpha} &= -\frac{T}{\Ds}\,\nu^\mu,
\label{eq:consistent-nu}\\
\Del^\mu{}_\alpha\Del^\nu{}_\beta\,\nabla_\lambda S_Q^{\lambda\alpha\beta} &= -\frac{2T}{\Ds}\,\delta\mathcal{M}^{\mu\nu},
\label{eq:consistent-m2}
\end{align}
where the second and third moments of the heavy-quark distribution function are
\begin{equation}
    T_Q^{\mu\rho}=\int\!dK\,k^\mu k^{\rho} f,\qquad S_Q^{\lambda\mu\rho}=\int\!dK\,k^\lambda k^\mu k^{\rho} f\,,
\end{equation}
so that $M^{\mu\nu}=\Del^\mu{}_\alpha\Del^\nu{}_\beta T_Q^{\alpha\beta}$. Notice that we introduced on the right-hand side the spatial diffusion coefficient $\Ds$, related to the momentum-diffusion coefficient $\kappa$ through
\begin{equation}
    \Ds = \frac{2T^2}{\kappa}\,.
\end{equation}
On $f=f_{\rm eq}+\delta f$, with $\delta f$ carrying $\nu^\mu$,
$\pi_Q^{\mu\nu}$ and $\Pi_Q$ (\cref{eq:app-deltaF}), the two moments read
\begin{align}
T_Q^{\mu\rho} &= \varepsilon_Q u^\mu u^{\rho} + P_Q\Del^{\mu\rho}
  + \frac{I_{31}}{P_Q}\bigl(u^\mu\nu^{\rho}+\nu^\mu u^{\rho}\bigr) + \delta\mathcal{M}^{\mu\rho},
\label{eq:TQ}\\
S_Q^{\lambda\mu\rho} &= I_{30}\,u^\lambda u^\mu u^{\rho}
  + \Bigl[I_{31}\,u^\lambda\Del^{\mu\rho} + \frac{I_{41}}{P_Q}\,u^\lambda u^\mu\nu^{\rho} \notag\\
  &\qquad + \frac{I_{42}}{P_Q}\,\Del^{\lambda\mu}\nu^{\rho}
  + \frac{I_{52}}{I_{42}}\,u^\lambda\pi_Q^{\mu\rho} \notag\\
  &\qquad + (\frac52 \frac{I_{52}}{I_{42}}-\frac32\frac{I_{31}}{P_Q})\,u^\lambda\Pi_Q\Del^{\mu\rho}\Bigr] + \text{cyclic},
\label{eq:S3}
\end{align}
with $\varepsilon_Q$ the equilibrium heavy-quark energy density, $I_{nq}$ the thermodynamic
integrals (\cref{eq:app-Inq}), and the bracket summed over the three cyclic permutations of the indices
$(\lambda\mu\rho)$.
Notice that the heavy-quark energy--momentum tensor itself is not conserved,
\begin{equation}
    \nabla_\lambda T_Q^{\lambda\mu}=-(T/\Ds)\,\nu^\mu+u^\mu \int dK\,E_k\,C[f]\,,
\end{equation}
and only the number current is conserved.

\textit{First moment.}
Written out, \cref{eq:consistent-nu} reads
\begin{equation}
\begin{aligned}
\taun\Bigl[\Del^\mu{}_\alpha\Dop\nu^\alpha &+ n\,a^\mu
   + \nu^\lambda\nabla_\lambda u^\mu\\[-2pt]
   &+ \nu^\mu\bigl(\theta+\Dop\ln\tfrac{I_{31}}{P_Q}\bigr)\Bigr] + \nu^\mu\\[2pt]
   &= -\frac{\Ds}{T}\,\nabla^{\langle\mu\rangle} P_Q - c_M\,\Del^\mu{}_\alpha\nabla_\beta\,\delta\mathcal{M}^{\alpha\beta},
\end{aligned}
\label{eq:consistent-nu-full}
\end{equation}
where $\Dop = u_{\mu} \nabla^{\mu}$ is the comoving derivative, $A^{\langle \mu \rangle }\equiv\Del^{\mu\nu}A_\nu$ is the vector component transverse to the fluid velocity, $a^\mu=\Dop u^\mu$ the fluid acceleration, $\theta=\nabla_\mu u^\mu$ its
expansion rate.
The transport coefficients are
\begin{equation}
\taun = \frac{\Ds I_{31}}{T P_Q},\quad
\kappa_n = \Ds\,n,\quad
c_M = \frac{\Ds}{T}.
\label{eq:taun-kappa}
\end{equation}
Notice that while the diffusion coefficients $\kappa_n$ and $c_M$ are fully determined by the collision integral, the relaxation time depends on the ansatz for $\delta f$.

This extends our previous work~\cite{Capellino2022HQDiffusionFluid,Capellino2023CharmFluidQGP}. We keep the terms that couple the heavy-quark diffusion current and density to the gradients of the fluid velocity and to its acceleration, and we evolve the second moment as a passive diagnostic.
Without these terms and without the temperature gradient on the right-hand side, one recovers the
Israel--Stewart relaxation equation for the diffusion current,
\begin{equation}
\taun\,\Del^\mu{}_\alpha\,\Dop\nu^\alpha + \nu^\mu
= -\kappa_n\,\nabla^{\langle \mu \rangle} \alpha\,.
\label{eq:matching-first}
\end{equation}

\textit{Second moment.}
The full expression for \cref{eq:consistent-m2} is reported in \cref{app:second-moment}. Beyond the relaxation term and the Navier--Stokes term it carries the
couplings of $\pi_Q^{\mu\nu}$ and $\Pi_Q$ to the background flow, and two sources that survive at
$\nu^\mu=0$. The transport coefficients are
\begin{equation}
\begin{aligned}
\tau_\pi &= \frac{\Ds I_{52}}{2TI_{42}}, &\qquad
\eta_Q   &= \frac{\Ds I_{42}}{2TP_Q},\\
\tau_\Pi &= \frac52\,\tau_\pi - \frac34\,\taun, &\qquad
\zeta_Q  &= \frac{2}{3}\eta_Q.
\end{aligned}
\label{eq:secondmom-coefs}
\end{equation}

We observe that $\tau_\pi<\tau_\Pi<\tau_n$ for $M\gg T$, i.e. in our regime of interest. For small enough gradients the hierarchy can therefore be truncated at finite order~\cite{HellerSpalinski2015,Romatschke:2017vte,Strickland:2017kux, Heller:2018qvh,Almaalol2022}.
The ansatz for $\delta f$ fixes the coefficients of $\pi_Q^{\mu\nu}$ and $\Pi_Q$ in $S_Q^{\lambda\mu\nu}$ (\cref{app:ingredients}). The collision term relaxes
shear and bulk at the same rate $2T/\Ds$.
Neglecting the coupling of the heavy-quark shear and bulk viscous sector with other fluid gradients, one recovers relaxation equations for $\delta\mathcal{M}^{\mu\nu}$. Exploiting the splitting in \cref{eq:shear-bulk-split}, one finds the analogue of the MIS equations for heavy-quark variables,
\begin{align}
\tau_\pi\,\Del^{\mu\nu}_{\alpha\beta}\,\Dop\,\pi_Q^{\alpha\beta}
+ \pi_Q^{\mu\nu} &= -2\eta_Q\,\sigma_{(\nu)}^{\mu\nu},
\label{eq:extended-piQ}\\[2pt]
\tau_\Pi\,\Dop\,\Pi_Q + \Pi_Q &= -\zeta_Q\,\theta_{(\nu)},
\label{eq:extended-PiQ}
\end{align}
where $\theta_{(\nu)}\equiv\nabla_\alpha\nu^\alpha$ and $\sigma_{(\nu)}^{\mu\nu}=\Del^{\mu\nu}_{\alpha\beta}\nabla^\alpha\nu^\beta$, with the symmetric traceless operator $\Delta^{\mu\nu}_{\alpha\beta}$ defined in \cref{eq:app-shear-def}. They have the structure of the shear and bulk relaxation equations of the fluid, with the gradients of the heavy-quark diffusion current in place of those of the fluid velocity.

All results below use \cref{eq:consistent-nu,eq:consistent-m2}. Together with the conservation law
\begin{equation}
\nabla_\mu\Ju = 0,
\label{eq:extended-conservation}
\end{equation}
\crefrange{eq:consistent-nu}{eq:S3} define the full transport-matched heavy-quark current system,
with the transport coefficients of \cref{eq:taun-kappa,eq:secondmom-coefs}. In this paper we evolve the second moment as a passive diagnostic: we drop $\delta\mathcal{M}^{\mu\nu}$ from $T_Q^{\mu\nu}$, so the second moment does not act back on the first. More detailed derivations can be found in \cref{app:matching}.

\section{Numerical setup}\label{sec:numericalsetup}

\subsection{Background fluid}\label{subsec:bgfluid}

The QGP background, without the heavy-quark sector, is evolved in Milne coordinates under boost invariance~\cite{Bjorken:1982qr} and azimuthal symmetry. The evolution is then 1+1 dimensional, in $(\tau,r)$. The MIS equations for temperature, fluid velocity, shear stress and bulk pressure are solved with \textsc{FluiduM}~\cite{Floerchinger:2018pje}, with the viscosities and the equation of state of Ref.~\cite{Capellino2023CharmFluidQGP}. The initial conditions come from a Monte Carlo Glauber model~\cite{Miller:2007ri} for Pb--Pb collisions at $\sqrt{s_\mathrm{NN}}=5.02$~TeV in the $0$--$5\%$ centrality class, with the parameters of Refs.~\cite{Vermunt:2023zsk, Nijs:2020ors}. The evolution starts at $\tau_0=0.4$ fm/$c$, with the shear stress and the bulk viscous pressure of the fluid set to zero.
The freeze-out surface is the isotherm $T(r(\tau_\mathrm{fo}),\tau_\mathrm{fo})=T_\mathrm{fo}=156\;\mathrm{MeV}$~\cite{Andronic:2017pug}. Both the Langevin and the hydrodynamic charm evolution run on this one background, through its temperature $T(r,\tau)$ and fluid velocity $u^\mu(r,\tau)$.

The codes of the background and of its initial conditions are public: \href{https://github.com/fafafrens/Fluidum.jl}{Fluidum.jl} and \href{https://github.com/AndreasKirchner/MonteCarloGlauber.jl}{MonteCarloGlauber.jl}.

\subsection{Heavy-quark fields}
The initial distribution of the heavy quarks is the product of a transverse-momentum distribution $f(p_T)$ and the spatial density $n(r,\tau_0)$,
\begin{equation}
\label{eq:HQphasespace_dist}
   f(p_T,r,\tau_0) = f(p_T)\,n(r,\tau_0).
\end{equation}
Here $f(p_T)$ is a density per $d^2p_T$ at midrapidity. Our default initial condition for the shape of $f(p_T)$ is the total charm differential production cross-section $d\sigma_{c\bar c}/(d^2p_T\,dy)$ at midrapidity from FONLL~\cite{Cacciari2012FONLL}, cut at $p_T=10$~GeV.
The density follows the event-averaged distribution of hard binary collisions, $n_{\rm hard}(r)\propto N_\mathrm{coll}(r)$, from the same Glauber model as the bulk. It is normalized to the charm-pair yield $N_{c\bar c}\approx24$, as in Ref.~\cite{Capellino2023CharmFluidQGP}.

In the Langevin simulation the initial transverse momenta and positions are sampled from \cref{eq:HQphasespace_dist}. The longitudinal momentum comes from the production kinematics, $p^{*}_z=0$ in the local fluid rest frame at $\tau_0$.
\Cref{app:pzinit} discusses this choice.

In the hydrodynamic simulation the initial charm density, the initial diffusion current and the components of the initial second moment are moments of the same distribution. The diffusion current vanishes, because the initial momenta are isotropic in the transverse plane at every point~\cite{Capellino2025CharmOutOfEquilibrium}.The bulk viscous pressure and the shear stress of the charm are nonzero at $\tau_0$. They follow from the FONLL transverse momenta and $p^{*}_z=0$. The code evolves the fugacity $\alpha$, initialized by inverting the heavy-quark equation of state,
\begin{equation}
   \alpha(r, \tau_0) = \ln\!\left(\frac{n_{\rm hard}(r)}{n_{\mathrm{eq}}(T(r,\tau_0),\alpha = 0)}\right)\,,
\end{equation}
where $n_{\mathrm{eq}}$ is the density of a classical free gas of charm quarks. Both descriptions therefore start from the same spatial profile $n_{\rm hard}(r,\tau_0)$. Hydrodynamics uses it to fix the fugacity field, and the Langevin code samples the positions from it. The charm equations start together with the QGP at $\tau_0$ and run until freeze-out.

The Langevin equation is solved with \href{https://github.com/RuwenSchulz/LangevInMedium.jl.git}{LangevInMedium.jl}. It propagates heavy quarks as Brownian particles on the background $T(r,\tau)$, $u^\mu(r,\tau)$, the stochastic equivalent of \cref{eq:fp-lrf}. In the local rest frame the process reads
\begin{equation}
dk^i=-\eta_D\,k^i\,dt+\sqrt{\kappa}\,dW^i\,,
\end{equation}
with $t$ the time in the local rest frame and $dW^i$ the Wiener increment. Each run evolves an ensemble of $10^7$ heavy quarks. At each proper time the particles are binned in radial shells, and $n$, $\nu^r$, $\pi_Q{}^r{}_r$, $\pi_Q{}^\phi{}_\phi$ and $\Pi_Q$ are read off the binned momentum moments. The split into $\pi_Q$ and $\Pi_Q$ assumes $P_Q=nT$. The validation of \cref{eq:consistent-m2} uses the combination $\delta\mathcal{M}^r{}_r=\pi_Q{}^r{}_r+\Pi_Q$, which does not depend on that split. The code is validated in \cref{app:lang_validation}.

The hydrodynamic heavy-quark equations are solved with \textsc{FluiduM}. The version we use is public at \href{https://github.com/RuwenSchulz/Fluidum.jl/tree/lp1-v1}{RuwenSchulz/Fluidum.jl}. As in Ref.~\cite{Capellino2023CharmFluidQGP}, the heavy quarks do not act back on the fluid: they do not enter the stress-energy tensor. We call this the probe limit and discuss it in \cref{sec:probe-limit-check}.
\subsection{Transport coefficients}

Both descriptions share one input, the spatial diffusion coefficient $\Ds$, or the dimensionless combination $\Ds T$. We use two prescriptions for it. The linear prescription is guided by lattice QCD~\cite{Altenkort:2023oms},
\begin{equation}
\Ds T(T) = aT + b,
\end{equation}
with $a = 1.765\;\mathrm{GeV}^{-1}$ and $b = -0.159$. We also use a constant prescription $\Ds T = 0.116$, the value of the linear one at $T_\mathrm{fo} = 0.156$~GeV. In the combination usually quoted, that is $2\pi T\Ds=0.73$. The linear prescription is larger at every temperature above $T_\mathrm{fo}$. All other transport coefficients, $\taun$,
$\tau_\pi$, $\tau_\Pi$, $\kappa_n$, $\eta_Q$, and $\zeta_Q$, follow from
\cref{eq:taun-kappa,eq:secondmom-coefs}.

\section{Characterization of the hydrodynamic evolution} \label{sec:probelimit}

\subsection{Testing the probe limit} \label{sec:probe-limit-check}

\begin{figure*}[!t]
\centering
\begin{minipage}[t]{0.49\textwidth}
\centering
\includegraphics[width=\linewidth]{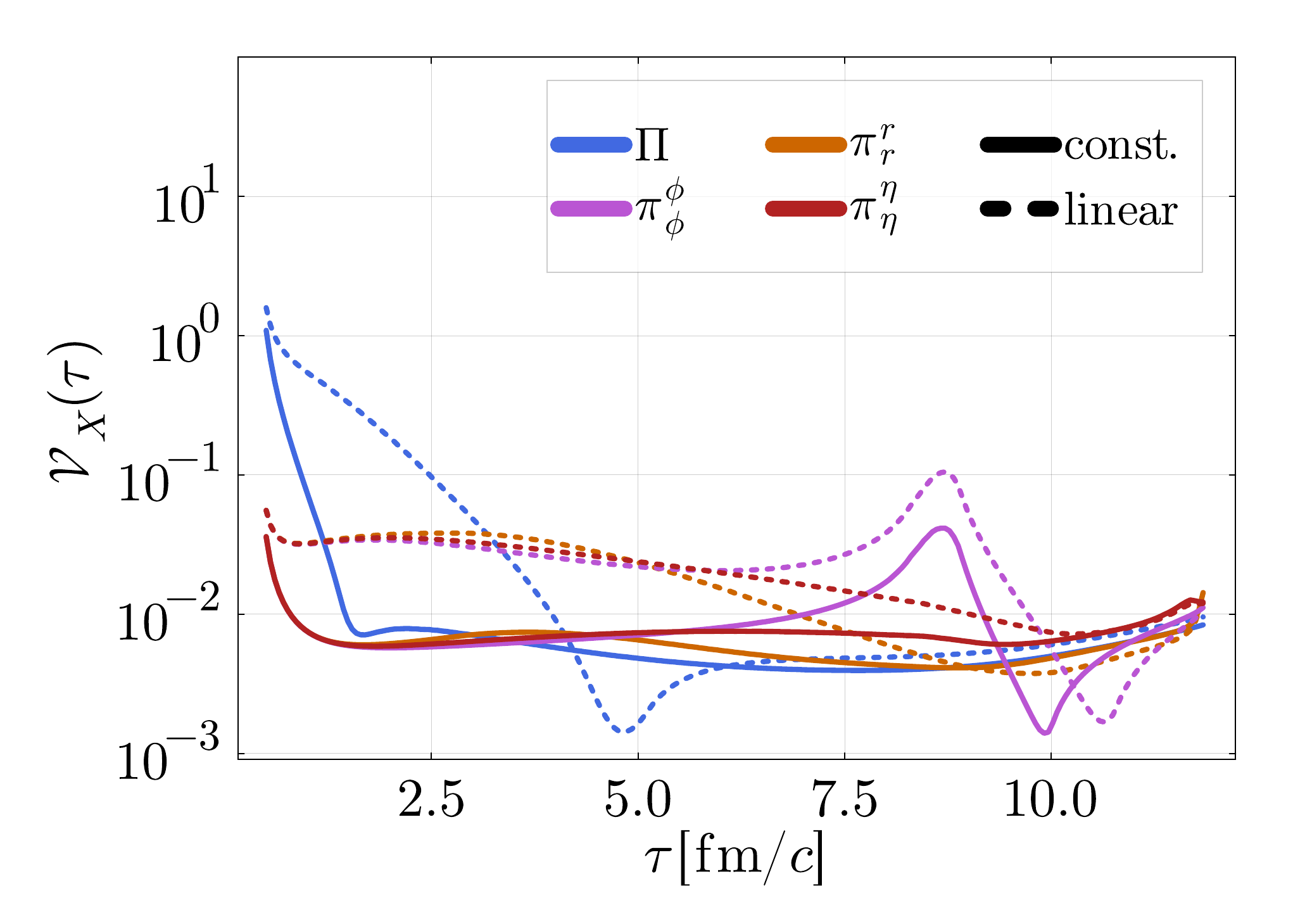}
\captionof{figure}{Heavy-quark-to-fluid stress ratio $\mathcal{V}_X(\tau)$, \cref{eq:VX-def}, for $X\in\{\Pi,\pi^r{}_r,\pi^\phi{}_\phi,\pi^\eta{}_\eta\}$. Solid: constant $\Ds T$; dotted: linear $\Ds T(T)$.}
\label{fig:viscous-comparison}
\end{minipage}\hfill
\begin{minipage}[t]{0.49\textwidth}
\centering
\includegraphics[width=\linewidth]{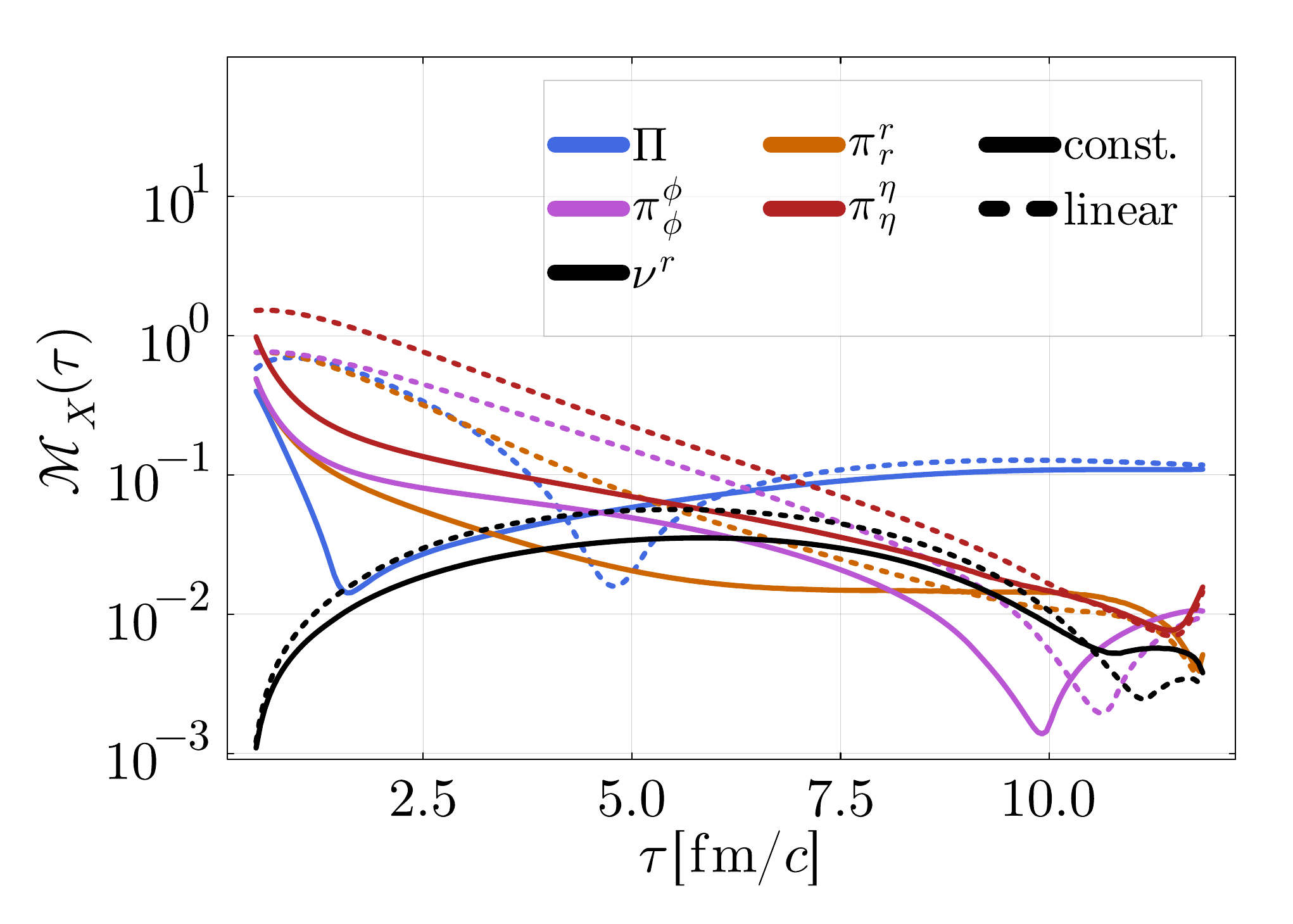}
\captionof{figure}{Out-of-equilibrium to equilibrium ratios $\mathcal{M}_X(\tau)$, \cref{eq:MX-def}. Solid: constant $\Ds T$; dotted: linear $\Ds T(T)$.}
\label{fig:hierarchy-physical}
\end{minipage}
\end{figure*}

The stress-energy tensor of the heavy quarks and the QGP is the sum of the fluid and the heavy-quark parts,
\begin{equation}
T^{\mu\nu}_\mathrm{tot} = T^{\mu\nu}_\mathrm{fluid} + T^{\mu\nu}_Q \,.
\end{equation}
The probe limit is $T^{\mu\nu}_\mathrm{tot} \approx T^{\mu\nu}_\mathrm{fluid}$. The equilibrium heavy-quark pressure is clearly negligible against that of the QGP. The dissipative currents are another matter, because the gradients of the heavy-quark fields can be large. We therefore compare each heavy-quark second-moment channel $X_Q$ with the fluid channel $X_{\rm fluid}$ it would add to, through the radially integrated ratio
\begin{equation}
\mathcal{V}_X(\tau)\equiv
\frac{\int_0^{r_\mathrm{fo}(\tau)}\!dr\,|r\,X_Q(\tau,r)|}
   {\int_0^{r_\mathrm{fo}(\tau)}\!dr\,|r\,X_\mathrm{fluid}(\tau,r)|},
\label{eq:VX-def}
\end{equation}
where $X\in\{\Pi,\pi^r{}_r,\pi^\phi{}_\phi,\pi^\eta{}_\eta\}$ are the bulk pressure and the diagonal shear components evolved by the fluid code. The independent components are $\pi^\phi{}_\phi$ and $\pi^\eta{}_\eta$, with $\pi^r{}_r=-(\pi^\phi{}_\phi+\pi^\eta{}_\eta)$ fixed by tracelessness, and $r_\mathrm{fo}(\tau)$ is the freeze-out contour.
\Cref{fig:viscous-comparison} shows the result. All channels except the bulk pressure stay about an order of magnitude or more below their fluid counterparts at all times. Only the bulk channel exceeds its fluid counterpart, for times shortly after initialization. For the constant prescription the decay of the initial bulk is relatively fast, while it is slightly slower for the linear prescription. Hence, for the majority of the evolution the probe limit is a good approximation, but we expect the linear prescription to show a larger imprint of the missing bulk feedback.
\subsection{Heavy-quark moment-to-moment comparison}
We define the
out-of-equilibrium to equilibrium ratio,
\begin{equation}
\mathcal{M}_X(\tau)\equiv
\frac{\int_0^{r_\mathrm{fo}(\tau)}\!dr\,|r\,X(\tau,r)|}
   {\int_0^{r_\mathrm{fo}(\tau)}\!dr\,|r\,N_X(\tau,r)|},
\label{eq:MX-def}
\end{equation}
where
\begin{equation*}
N_X(\tau,r) =
\begin{cases}
  n(\tau,r) & X = \nu^r, \\[4pt]
 P_Q(\tau,r)           & X \in \{\Pi_Q,\,\pi_Q{}^r{}_r,\,\pi_Q{}^\phi{}_\phi,\,\pi_Q{}^\eta{}_\eta\},
\end{cases}
\end{equation*}
with $n$ the heavy-quark density and $P_Q = nT$ the heavy-quark equilibrium pressure.
The ratio is an inverse Reynolds number, $\mathrm{Re}^{-1}\equiv |X|/N_X$, averaged over the radial extent of the QGP. It measures how close to equilibrium the heavy quarks are as the QGP evolves.
\Cref{fig:hierarchy-physical} shows the result, solid for constant $\Ds T$ and dotted for linear $\Ds T(T)$. The first-moment ratio stays more than an order of magnitude below one throughout the evolution, for both prescriptions. This supports the expansion $f\sim f_{\rm eq}+\delta f$ with $\delta f$ written in terms of dissipative currents~\cite{Capellino2025CharmOutOfEquilibrium,Capellino2023CharmFluidQGP,Denicol2012}.
The second moments are largest right after initialization, while the charm relaxes from its initial momenta. This holds equally for the constant and the linear prescription. The second-moment ratios show a more interesting behavior. With the constant prescription the second-moment channels quickly decay to one to two orders of magnitude below their equilibrium counterparts. With the linear prescription the decay is systematically slower, and the second-moment contribution stays larger and therefore more relevant for the majority of the evolution.
Dropping $\delta\mathcal{M}^{\mu\nu}$ from $T_Q^{\mu\nu}$ in \cref{eq:TQ} and keeping the second moments as a diagnostic only should therefore be safe for the constant prescription. For the linear one the second-moment contribution is several times larger during the first few fm/$c$. The comparison with Langevin in \cref{sec:results} shows how well the resulting hydrodynamics still works, and \cref{app:closure-operator} measures the feedback of the second moment on the first at the level of the operators.

\subsection{Knudsen number}
\label{sec:knudsen-results}

We define the Knudsen number,
\begin{equation}
K_\theta(\tau,r)\equiv\taun\,|\theta|\,,
\label{eq:Ktheta}
\end{equation}
which compares the expansion rate of the fluid, $\theta\equiv\nabla_\mu u^\mu$, with the relaxation time of the charm quarks, $\taun$. It is the heavy-quark analogue of the Knudsen number that organizes the gradient expansion in MIS hydrodynamics~\cite{Denicol2012,Romatschke:2017vte,Kurkela:2018wud,Schlichting:2025qhb}. For $K_\theta<1$ the basic condition for a fluid description of charm is met. We want to know whether it is met before freeze-out, at least for part of the lifetime of the QGP. For Bjorken flow this was worked out analytically in Ref.~\cite{Capellino2022HQDiffusionFluid}. Here we evaluate it on the realistic background.

\begin{figure*}[!t]
\centering
\includegraphics[width=0.92\textwidth]{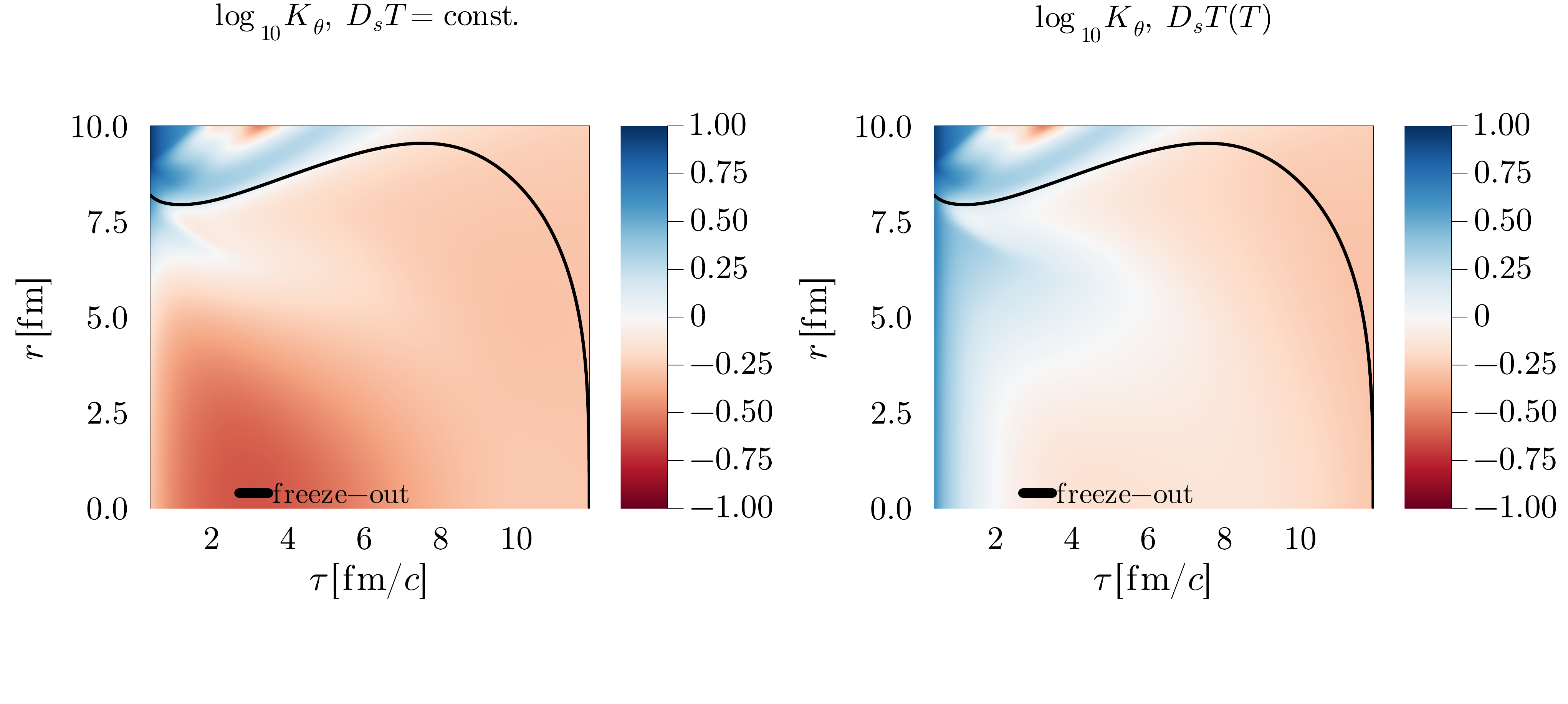}
\caption{Knudsen number $\log_{10}K_\theta$ for constant $\Ds T$ (left) and linear $\Ds T(T)$ (right). Red: $K_\theta<1$; white: $K_\theta\sim1$; blue: $K_\theta>1$. Black: freeze-out contour.}
\label{fig:knudsen-physical}
\end{figure*}

\Cref{fig:knudsen-physical} shows $\log_{10}K_\theta$ in the $(\tau,r)$ plane for the two prescriptions, with the freeze-out contour in black. For the constant $\Ds T = 0.116$ the charm dynamics is expected to be largely hydrodynamic with Knudsen numbers mostly below one. Only the early part of the freeze-out surface, where little charm freezes out, experiences $K_\theta>1$. With the linear $\Ds T(T)$, on the other hand, the Knudsen number exceeds one during the first few fm/$c$ and is below one at later times, when most of the charm freezes out. We therefore expect systematically larger deviations between the Langevin and hydrodynamic descriptions for the linear prescription than for the constant one. This fact is already supported by the out-of-equilibrium to equilibrium ratios of \cref{fig:hierarchy-physical}, which are larger for the linear prescription than for the constant one.

\section{Comparing Langevin with hydrodynamics}\label{sec:results}

\subsection{Limiting cases}
\label{sec:limiting-cases}
\textit{Non-diffusive case.} For $\Ds T=0$ the hydrodynamic current is $J^\mu=nu^\mu$ at all times. The charm spectrum at freeze-out is then the Maxwell--J\"uttner distribution of the medium, as the charm does not develop an out-of-equilibrium component. In the Langevin description $\Ds T\to0$ means $\kappa\to\infty$. The relaxation time $1/\eta_D\propto1/\kappa$ then vanishes, while the Einstein relation keeps the equilibrium distribution fixed. Any initial momentum distribution therefore relaxes to local equilibrium arbitrarily fast. Hence the hydrodynamic and Langevin descriptions in this case coincide in position and in momentum space.

\textit{Static, uniform background.}
Consider next a static, uniform background with the charm quarks uniformly distributed and a finite $D_s$. Neither description develops a diffusion current, as the fugacity gradient vanishes. Density and current in coordinate space therefore agree at all times. The momentum distributions do not. The Langevin ensemble relaxes towards kinetic equilibrium on the timescale $1/\eta_D$ (\cref{app:lang_validation}), while the hydrodynamic spectrum of \cref{eq:cooper-frye} is the equilibrium one from the start. In momentum space we can only expect agreement for $\tau\gg1/\eta_D$.

\subsection{Charm density inside the QGP}\label{sec:charge-density}
We compare the hydrodynamic charge density with Langevin runs started from three momentum distributions: the FONLL profile and two analytic ones,
\begin{align}
f_{\mathrm{th}}(p_T;r) &= \mathcal{N}_{\mathrm{th}}(r)\,
\exp\!\left[-\frac{\sqrt{M^2+p_T^2}}{T(r,\tau_0)}\right],\\
f_{\delta}(p_T) &= \mathcal{N}_{\delta}\,
\exp\!\left[-\frac{(p_T-p_0)^2}{2\sigma_p^2}\right],
\end{align}
with $M=1.5\;\mathrm{GeV}$, $p_0=1.5\;\mathrm{GeV}$, $\sigma_p=0.05\;\mathrm{GeV}$, and $\mathcal{N}_{\mathrm{th}}(r)$ and $\mathcal{N}_{\delta}$ fixed by $\int d^2p_T\,f=1$, so that all three momentum initializations start from the same spatial profile $n_{\rm hard}(r)$. We call them local thermal and narrow Gaussian, respectively. The sampling is described in \cref{app:sampling}, and the resulting $p_T$ distributions are shown in \cref{fig:appendix-initial-momentum-profiles}.

\begin{figure*}[tbp]
\centering
\begin{minipage}[t]{0.48\textwidth}
\centering
\includegraphics[width=\linewidth]{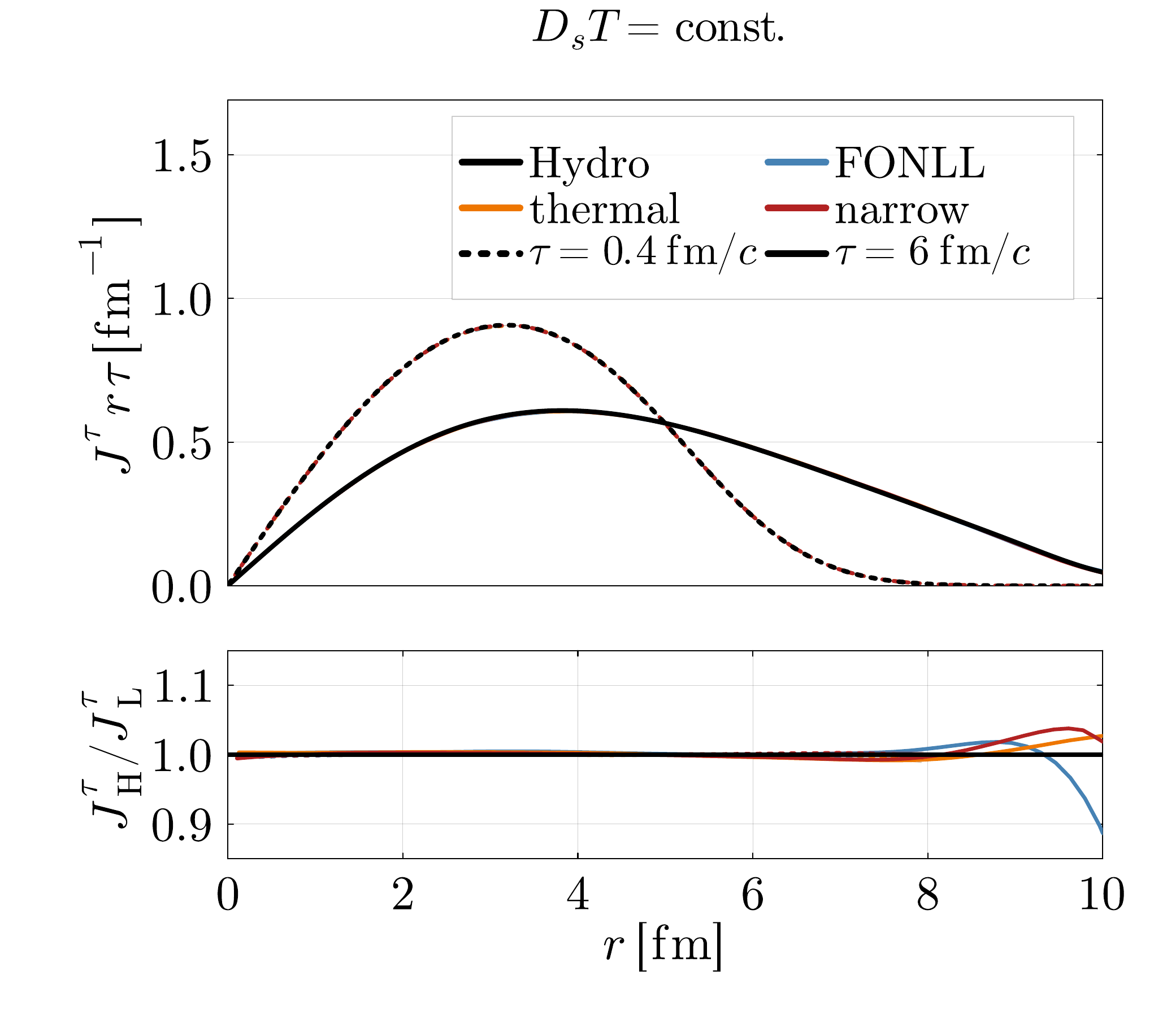}
\caption{
Charge density $J^\tau r\tau$ on the physical Pb--Pb background with the constant prescription $\Ds T=0.116$. Black: hydrodynamics; blue, orange, red: Langevin from FONLL, local-thermal and narrow-Gaussian initial momenta. Solid: $\tau=6$~fm/$c$; dotted: $\tau=0.4$~fm/$c$. Below: hydrodynamic to Langevin ratio $J^\tau_\mathrm{H}/J^\tau_\mathrm{L}$ for each start. Bands: $1\sigma$ statistical error of the Langevin runs.}
\label{fig:jtau-const}
\end{minipage}\hfill
\begin{minipage}[t]{0.48\textwidth}
\centering
\includegraphics[width=\linewidth]{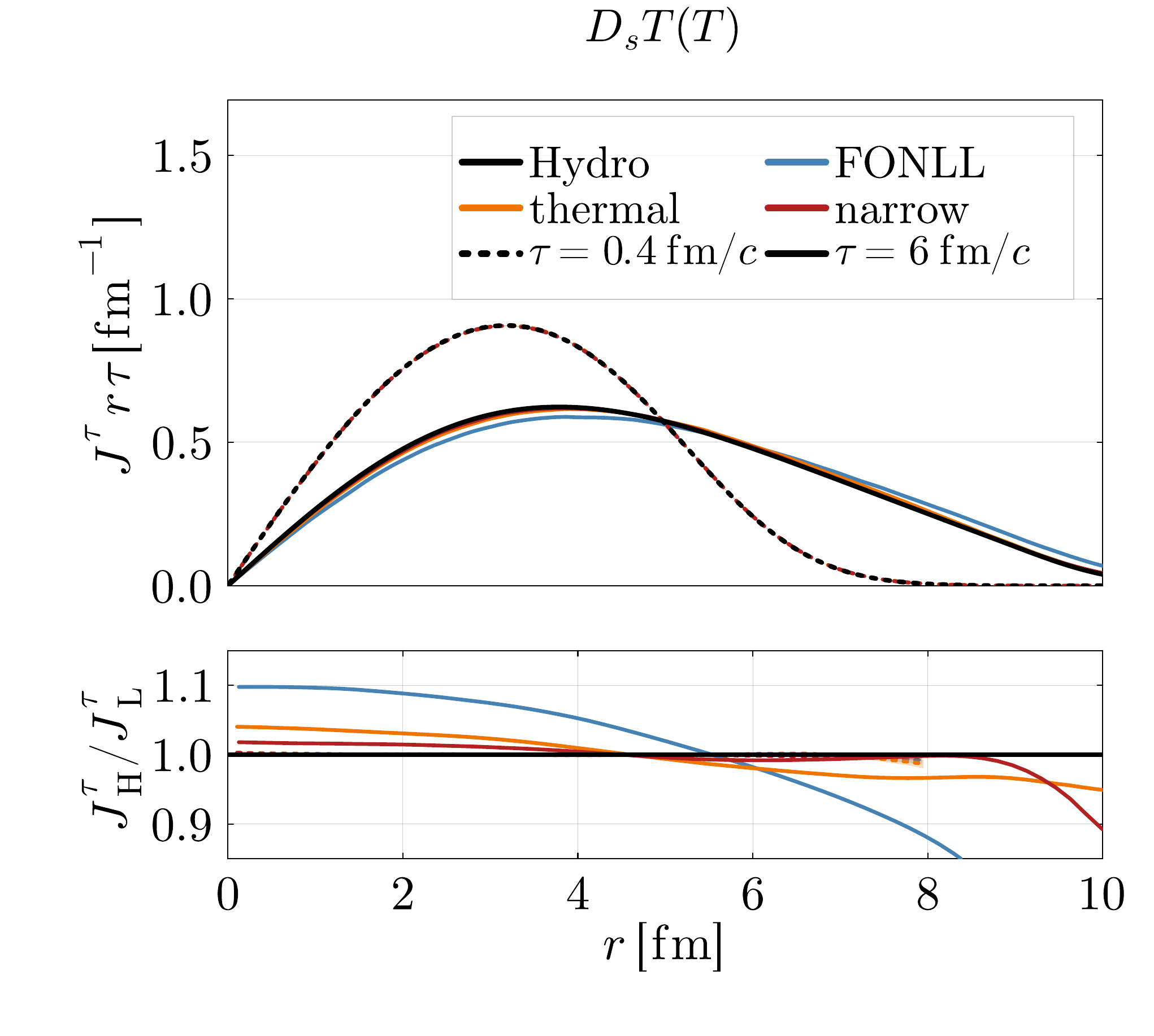}
\caption{As \cref{fig:jtau-const}, with the linear prescription $\Ds T(T)$.}
\label{fig:jtau-linear}
\end{minipage}
\end{figure*}

\Cref{fig:jtau-const,fig:jtau-linear} show the physical Pb--Pb background, for the constant $\Ds T=0.116$ and for the linear $\Ds T(T)$. Each compares the charge density $J^\tau r\tau$ of the hydrodynamic solution with the Langevin runs from all three initial momentum distributions, at $\tau=0.4$ and $6$~fm/$c$. For the constant prescription the three ensembles agree with hydrodynamics wherever the charge sits: inside
$r=5$~fm the ratio stays close to one for every start. For the linear prescription they separate. The FONLL run has transported charge further out, and the ratio shows deviations of about ten percent near the axis. For the local-thermal and narrow-Gaussian runs it stays below five percent inside $r=5$~fm. The linear prescription couples the charm more weakly than the constant one at every temperature above $T_\mathrm{fo}$. The relaxation is slower, and the second moments stay large for longer (\cref{fig:hierarchy-physical}).
The initial momentum distribution is then remembered in the spatial distribution of the charm quarks, as it is in the spectra (\cref{sec:freezeout-spectra}).

\subsection{Transverse-momentum spectra at freeze-out}
\label{sec:freezeout-spectra}
While it is clear how to perform a comparison in coordinate space, as densities and currents are naturally defined in both approaches, we need to specify how to obtain a momentum distribution for the charm quarks from a hydrodynamic description.
We do so by adopting a Cooper--Frye prescription~\cite{Cooper:1974mv}, i.e.\ by computing the flux of charm quarks crossing an isothermal freeze-out surface,
\begin{equation}
    k^0\,\frac{dN}{d^3k}
    =\frac{g}{(2\pi)^3}\int_{\Sigma}d\Sigma_\mu k^\mu f(x, k)\,,
    \label{eq:cooper-frye}
\end{equation}
with $g$ of \cref{eq:Jmu-def}.

The distribution function $f$ is then defined via \cref{eq:f_exp}, with $f_0\equiv f_{\rm eq}$ the
Maxwell--J\"uttner equilibrium of \cref{eq:feq} and $\delta f=\delta f_1+\delta f_2$. The first-moment
correction carries the diffusion current~\cite{Capellino2022HQDiffusionFluid},
\begin{equation}
\delta f_1\propto f_0\,\nu_\mu k^{\langle\mu\rangle},
\label{eq:deltaf1-main}
\end{equation}
and the second-moment correction carries the shear and bulk stresses,
\begin{equation}
\delta f_2\propto f_0\Bigl[\pi_{Q\,\mu\nu}k^{\langle\mu}k^{\nu\rangle}+\Pi_Q\Bigl(\Delta_{\mu\nu}k^\mu k^\nu-\frac{3I_{31}}{I_{10}}\Bigr)\Bigr].
\label{eq:deltaf2-main}
\end{equation}
Notice that to preserve the total number of charm quarks, the spectra must receive a contribution from the charm
located outside $\Sigma$ at the initial time. The semi-analytic expression for the charm spectrum as well as the full version of \cref{eq:deltaf2-main} are reported in \cref{app:spectrum}.
We remark that in \cref{eq:deltaf2-main} we made use of an out-of-equilibrium parametrization that includes the bulk viscous pressure, but keeps the density of charm fixed to the equilibrium one (see~\cref{app:spectrum}).

In the Langevin case the spectrum is built from the ensemble itself: each charm quark is
binned in $p_T$ with its momentum at the point where it crosses the freeze-out surface $\Sigma$ for the last time. No expansion of the form \cref{eq:f_exp} enters.
\begin{figure*}[t]
\centering
\includegraphics[width=\linewidth]{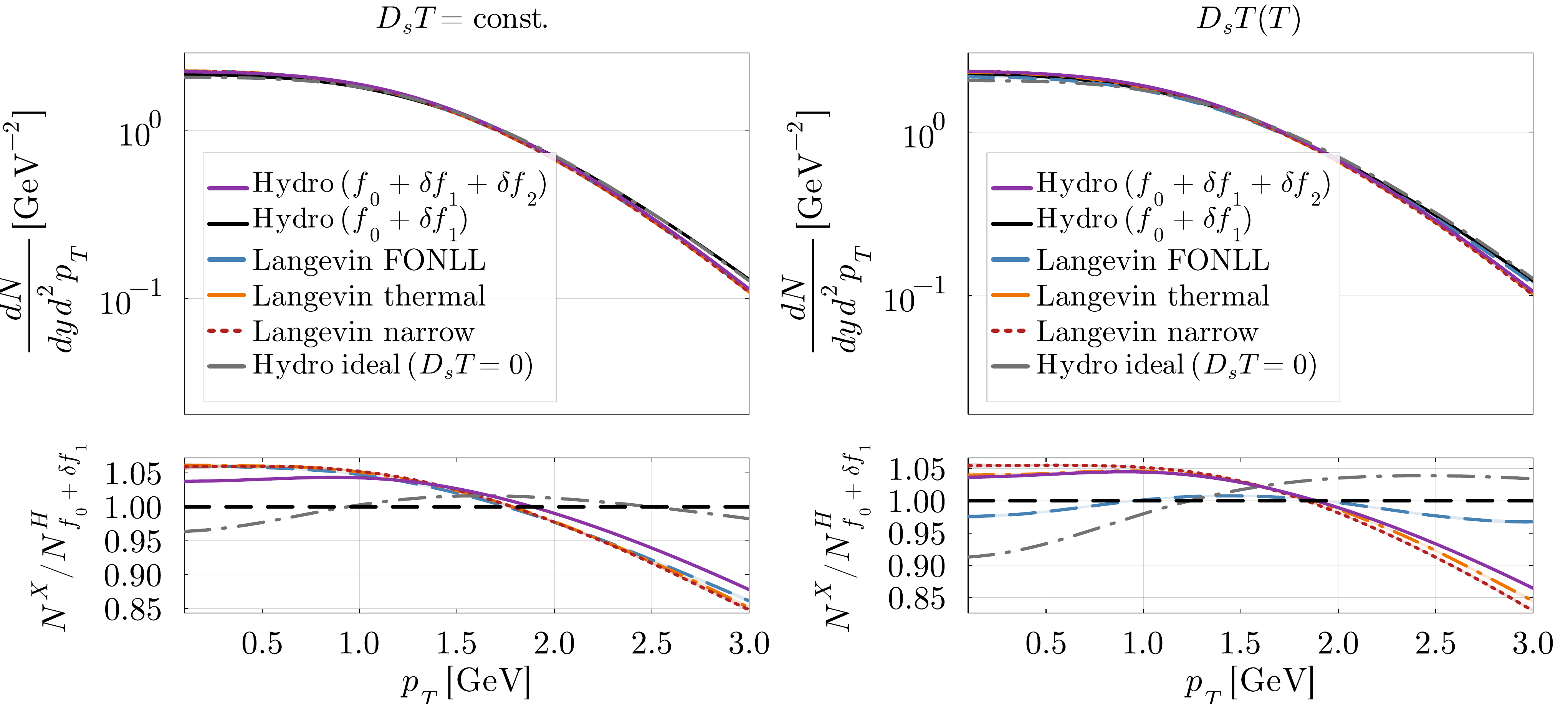}
\caption{
Charm $p_T$ spectra at midrapidity. Black: hydrodynamics $f_0+\delta f_1$. Purple: hydrodynamics $f_0+\delta f_1+\delta f_2$. Blue dashed, orange dash-dotted, red dotted: Langevin from FONLL, local-thermal and narrow-Gaussian initial momenta. Gray dash-dotted: ideal charm, $\Ds T=0$. Left constant $\Ds T$, right linear $\Ds T(T)$. Below: ratio to hydrodynamics $f_0+\delta f_1$.}
\label{fig:freezeout-spectra-3dcf}
\end{figure*}

\Cref{fig:freezeout-spectra-3dcf} shows the charm spectra at midrapidity from hydrodynamics and Langevin. The hydrodynamic curves correspond to the ideal, non-diffusive case (gray dash-dotted line), the finite-diffusion case with the out-of-equilibrium correction stemming from diffusion only (solid black), and the freeze-out parametrization that includes first and second moments (solid purple curve). The Langevin spectra are shown for the three initial momentum distributions. All curves are absolutely normalized, since both descriptions start from the same number of charm quarks and this charge is conserved. The left panel is constant $\Ds T$, the right panel linear $\Ds T(T)$.

We now discuss the hydrodynamic results. First of all, including out-of-equilibrium corrections does not only modify the tail of the momentum distribution, but induces a tilt of the whole spectrum. This is required by number conservation, as the integral of the spectrum must remain the same with or without the corrections. Secondly, we see how the impact of the second-moment dissipative corrections (i.e.\ the change from the black to the purple curve) is not negligible and yields an enhancement of charm at lower transverse momenta.

Now let us focus on the Langevin results only. With the constant prescription, the impact of the different initial condition on the momentum distribution is almost completely lost. This is in agreement with what was observed in the comparisons of the charm densities and dissipative corrections analyzed before. For the linear prescription this is not the case. In particular, the FONLL result differs from the other two Langevin curves at low and at high transverse momentum, and crosses them in between.

Finally, let us compare the hydrodynamic and Langevin results with each other. For constant $\Ds T$ the agreement improves clearly once the second-moment correction $\delta f_2$ is included. This suggests that the reason for the residual mismatch between the two descriptions is only partly to be found in the disagreement between the charm dynamics in the QGP that they implement. An important part of it stems instead from the way to translate the information from the fluid fields into the final charm distribution function. The inclusion of out-of-equilibrium corrections may also be done by a parametrization resulting from working in the heavy-quark Eckart frame, effectively resumming higher moments into a heavy-quark specific temperature and velocity. We leave the exploration and discussion of that to future work.

For linear $\Ds T$ the agreement depends on the initial momentum distribution. With $\delta f_2$ the hydrodynamic curve follows the local-thermal and narrow-Gaussian runs, but not the FONLL run, because the charm still remembers its initial momenta at freeze-out (\cref{sec:charge-density}). One way to tackle this would be to include the feedback of higher-order moments on the first one. We leave this study for future work.

\section{Conclusions}\label{sec:concl}
In this work we compared, systematically, the M\"uller--Israel--Stewart
description of charm quarks in an expanding QGP with the Langevin kinetic theory
it is derived from. Both evolve on the same background for central Pb--Pb
collisions at LHC energies, and the only shared input is the spatial diffusion
coefficient $\Ds T$. We considered a constant $\Ds T$ and a linear,
lattice-motivated $\Ds T(T)$ prescription, which couples the charm more weakly at high
temperature.

The hydrodynamic description is internally consistent: the charm quarks act as
probes of the medium, and the diffusion current stays small compared with the
equilibrium density throughout the evolution. For constant $\Ds T$ the
heavy-quark Knudsen number is below one almost everywhere before freeze-out. For
the linear $\Ds T(T)$ prescription, it exceeds one during the first few fm/$c$, and the second
moments relax more slowly. Even so, it falls below one well before most of the
charm freezes out.

This is reflected in the comparison with Langevin. For constant $\Ds T$ the charm
densities agree throughout the QGP, and the Langevin results lose the memory of
the initial momentum distribution before freeze-out, possibly hinting at attractor behavior~\cite{Chen:2026chk}. Most of the remaining
difference in the spectra disappears once second-moment corrections enter the
freeze-out distribution, which identifies the reconstruction of the distribution
function as the main residual source of discrepancy. Remarkably, hydrodynamics
still captures the charm dynamics well with the linear $\Ds T(T)$, despite the
large early Knudsen numbers: densities agree within ten percent in the region where most of the charm is located, and with
second-moment corrections the spectra follow the Langevin results closely for the
local-thermal and narrow-Gaussian initial conditions. Only for the most
out-of-equilibrium start, the FONLL spectrum, does the Langevin evolution keep a
large memory of the initial momenta up to freeze-out.

The natural next step is to let the bulk and shear stresses of the charm act back
on the diffusion current. In the present work the second moment is evolved only
as a diagnostic, and the size of its feedback early on (\cref{app:closure-operator})
suggests it could capture the residual dependence on the initial condition.

In the future, a study investigating smaller collision
systems such as oxygen-oxygen~\cite{Capellino2025CharmHeavyToLightIons,schulz-light-ion-workshop}, recently collided at the LHC, will further probe where a hydrodynamic description of heavy quarks
holds and where it breaks down.

\section*{Acknowledgments}
The authors thank Eduardo Grossi, Andrea Dubla and Andrea Beraudo for insightful discussions, and Rossana Facen for providing input and help with the hydrodynamic simulations.
This work is part of and supported by the DFG Collaborative Research Centre ``SFB 1225 (ISOQUANT)''.
\FloatBarrier

\appendix
\crefalias{section}{appendix}\crefalias{subsection}{subappendix}
\section{Coordinates and geometry}
\label{app:geometry}
We work in Milne coordinates, with boost invariance along $z$ and rotational invariance in the transverse plane. The system is then $1{+}1$ dimensional, in $(\tau,r)$. The metric is
\begin{equation}
    ds^2 = -d\tau^2 + dr^2 + r^2\, d\phi^2 + \tau^2\, d\eta^2,
\end{equation}
with the metric tensor
\begin{equation}
    g_{\mu\nu} = \mathrm{diag}(-1,\, 1,\, r^2,\, \tau^2),
\end{equation}
where $\tau = \sqrt{t^2 - z^2}$ is the longitudinal proper time, $\eta = \frac{1}{2}\ln\frac{t+z}{t-z}$ the space-time rapidity, and $(r,\phi)$ are polar coordinates in the transverse plane.

\section{Derivation of the moment equations}
\label{app:matching}

This appendix derives \cref{eq:consistent-nu,eq:consistent-m2} in their written-out forms,
\cref{eq:consistent-nu-full} and \cref{eq:app-consistent-piQ,eq:app-consistent-PiQ}, from the
Fokker--Planck equation. Each derivation has three parts: the collision moment, the streaming
moment, and the equation that equates the two.

\subsection{Ingredients}
\label{app:ingredients}

We collect a few ingredients that enter throughout. The first is the Einstein relation
\begin{equation}
\eta_D = \frac{\kappa}{2E_k T},
\label{eq:app-FDR}
\end{equation}
which eliminates $\eta_D$ in favor of $\kappa$ and makes $f_{0,k}\equiv f_{\rm eq}(k)$ of
\cref{eq:feq} the stationary state. With $\kappa$ independent of momentum, $\eta_D E_k=\kappa/2T$ is a
constant.

The second is the off-equilibrium ansatz~\cite{Denicol2012}
\begin{align}
\delta f_k
&= f_{0,k}\Bigl(
a_1\,\nu_\alpha k^{\langle\alpha\rangle}
+a_2\,\pi_{Q\,\alpha\beta}\,k^{\langle\alpha}k^{\beta\rangle} \nonumber\\
&\hspace{3.2em}+{a_2\,\Pi_Q\Bigl[\Del_{\alpha\beta}k^\alpha k^\beta-\frac{3I_{31}}{I_{10}}\Bigr]}\Bigr),
\label{eq:app-deltaF}
\end{align}
where the coefficients are momentum independent, $a_1=1/P_Q$ and $a_2=1/(2I_{42})$.
The last term carries the bulk pressure and keeps the density unchanged, $\int dK\,E_k\,\delta f=0$, so it is consistent with the matching
condition $n=n_{\rm eq}$.
The coefficients $a_1$ and $a_2$ are fixed by requiring that the corresponding moments of \cref{eq:app-deltaF} give $\nu^\mu$, $\pi_Q^{\mu\nu}$ and $\Pi_Q$.

The thermodynamic integrals are
\begin{equation}
I_{nq} = \frac{1}{(2q+1)!!}\int\!dK\,E_k^{\,n-2q}k^{2q}f_{0,k},
\label{eq:app-Inq}
\end{equation}
with $n=n_{\rm eq}=I_{10}$, $\varepsilon_Q=I_{20}$ and $P_Q=I_{21}=Tn$.
Written covariantly, the kinetic equation is $X[f]=C[f]$,
with $X$ the Liouville operator of the geodesic
flow~\cite{Sarbach:2013fya,Sarbach:2013uba,Acuna-Cardenas:2021nkj} and $C[f]$ the right-hand side of
\cref{eq:fp-lrf}. The flow of $X$ preserves the invariant measure of the mass shell, so the
integral of $X[A]$ is a divergence for any
$A$~\cite{deGroot:1980,Cercignani:2002,Sarbach:2013uba},
\begin{equation}
\int\!dK\,X[A]=\frac{1}{\sqrt{-g}}\,\partial_\mu\Bigl(\sqrt{-g}\int\!dK\,k^\mu A\Bigr).
\label{eq:app-liouville}
\end{equation}
With $A=k^\nu f$ and $A=k^\mu k^\nu f$ the connection terms recombine into covariant divergences,
\begin{equation}
\int\!dK\,k^\nu X[f]=\nabla_\mu T_Q^{\mu\nu},\qquad
\int\!dK\,k^\mu k^\nu X[f]=\nabla_\lambda S_Q^{\lambda\mu\nu},
\label{eq:app-moment-divergence}
\end{equation}
so that the moment balances are
\begin{equation}
\nabla_\lambda T_Q^{\lambda\mu}=\int\!dK\,k^\mu\,C[f],\qquad
\nabla_\lambda S_Q^{\lambda\mu\nu}=\int\!dK\,k^\mu k^\nu\,C[f],
\label{eq:app-balances}
\end{equation}
exact for any $f$ and in any frame.

As a consequence $T_Q^{\mu\nu}$ is not conserved: its divergence is what the bath
exchanges with the heavy quarks, $\nabla_\lambda T_Q^{\lambda\mu}=-(T/\Ds)\,\nu^\mu+u^\mu Q$ with
$Q=\int dK\,(-u\cdot k)\,C[f]$, and only $J^\mu$ is conserved. We keep the parts transverse to $u^\mu$, which evolve $\nu^\mu$ and $\delta\mathcal{M}^{\mu\nu}$.

\subsection{First moment}
\label{app:first-moment}

\textit{Collision integral moment.}
With the weight $k^{\langle\mu\rangle}=\Del^{\mu\nu}k_\nu$ the diffusion piece of $C[f]$ is a total derivative and
vanishes, and the drag piece, with \cref{eq:app-FDR} inserted, returns the current:
\begin{equation}
\int\!dK\,k^{\langle\mu\rangle}\,C[f]=-\frac{\kappa}{2T}\,\nu^\mu=-\frac{T}{\Ds}\,\nu^\mu,
\qquad \Ds\equiv\frac{2T^2}{\kappa}.
\label{eq:app-C1}
\end{equation}
The collision term acts on the first moment as pure relaxation at the rate $T/\Ds$, for any $f$.

\textit{Streaming moment.}
On $f_{0,k}+\delta f_k$ the second moment $T_Q^{\mu\rho}=\int dK\,k^\mu k^{\rho} f$ is \cref{eq:TQ}: the
equilibrium part gives $\varepsilon_Qu^\mu u^{\rho}+P_Q\Delta^{\mu\rho}$, the rank-1 term of $\delta f_k$
the energy flux $(I_{31}/P_Q)(u^\mu\nu^{\rho}+\nu^\mu u^{\rho})$, and the rank-2 term
$\delta\mathcal{M}^{\mu\rho}$ by construction. Its projected divergence is
\begin{equation}
\begin{aligned}
\Del^\mu{}_\alpha\nabla_\lambda T_Q^{\lambda\alpha}
&=(\varepsilon_Q+P_Q)\,a^\mu+\nabla^{\langle\mu\rangle} P_Q
 +\Del^\mu{}_\alpha\nabla_\lambda\delta\mathcal{M}^{\lambda\alpha}\\
&\quad+\frac{I_{31}}{P_Q}\Bigl[\Del^\mu{}_\alpha\Dop\nu^\alpha+\nu^\lambda\nabla_\lambda u^\mu\\
&\qquad+\nu^\mu\bigl(\theta+\Dop\ln\tfrac{I_{31}}{P_Q}\bigr)\Bigr],
\end{aligned}
\label{eq:app-divT}
\end{equation}
with $a^\mu=\Dop u^\mu$ the acceleration and $\theta=\nabla_\mu u^\mu$ the expansion rate of the
fluid, and $\nabla^{\langle\mu\rangle}\equiv\Del^{\mu\nu}\nabla_\nu$ the transverse gradient. The first two terms come from the equilibrium part, the third from
$\delta\mathcal{M}^{\mu\nu}$ and the bracket from the $\nu^\mu$ terms.
$P_Q=I_{21}$ depends on position only through $\alpha$ and $T$. Differentiating \cref{eq:feq} under the
integral gives $\partial P_Q/\partial\alpha=I_{21}=Tn$ and
$\partial P_Q/\partial T=I_{31}/T^2=(\varepsilon_Q+P_Q)/T$, so
\begin{equation}
\nabla^{\langle\mu\rangle} P_Q = Tn\,\nabla^{\langle\mu\rangle}\alpha + \frac{I_{31}}{T^2}\,\nabla^{\langle\mu\rangle} T,
\label{eq:app-gradP0}
\end{equation}
the Gibbs--Duhem relation in the variables $\alpha$ and $T$.

\textit{Result.}
Equating \cref{eq:app-divT,eq:app-C1} and multiplying by $\Ds/T$ gives \cref{eq:consistent-nu-full},
with $\varepsilon_Q+P_Q=n\,I_{31}/P_Q$ from $I_{31}=T(\varepsilon_Q+P_Q)$ and the transport
coefficients
\begin{equation}
\taun = \frac{\Ds I_{31}}{TP_Q} = \Ds z\frac{K_3(z)}{K_2(z)},\quad
\kappa_n = \Ds n,\quad
c_M = \frac{\Ds}{T}.
\label{eq:app-tc-first}
\end{equation}
Here $z\equiv M/T$, and $I_{31}/P_Q=(\varepsilon_Q+P_Q)/n$ is the enthalpy per heavy
quark. Non-relativistically this yields the known result for Brownian motion, $\taun\to M\Ds/T=1/\eta_D$.

\textit{First order.}
At first order in the gradients $\delta f$ is itself first order, so its streaming contributions in
\cref{eq:app-divT} are second order, while \cref{eq:app-C1} is exact. The first-order current is
therefore
\begin{equation}
\begin{aligned}
\nu^\mu&=-\frac{\Ds}{T}\,\Del^\mu{}_\alpha\nabla_\lambda T_{\rm eq}^{\lambda\alpha}\\
&=-\kappa_n\nabla^{\langle\mu\rangle}\alpha-\taun n\,\bigl(a^\mu+\nabla^{\langle\mu\rangle}\ln T\bigr),
\end{aligned}
\label{eq:app-first-order}
\end{equation}
with $T_{\rm eq}^{\mu\nu}=\varepsilon_Qu^\mu u^\nu+P_Q\Del^{\mu\nu}$. It does not depend on the
ansatz for $\delta f$, which enters only $\taun$, the rate at which \cref{eq:app-first-order} is reached, and the
second-order couplings in the bracket of \cref{eq:consistent-nu-full}.

\textit{Homogeneous reduction.}
In the local rest frame of a homogeneous fluid, $a^\mu=0$, $\theta=0$, $\nabla_\nu u^\mu=0$ and
$\Dop(I_{31}/P_Q)=0$, and \cref{eq:consistent-nu-full} reduces to
\begin{equation}
\taun\,\partial_t\nu^l + \nu^l
= -\frac{\Ds}{T}\,\partial^l P_Q
  - c_M\,\partial_i\,\delta\mathcal{M}^{il},
\label{eq:app-first-combined}
\end{equation}
with $\partial^lP_Q$ from \cref{eq:app-gradP0}. Without the feedback term this is
\cref{eq:matching-first} with the coefficients of \cref{eq:taun-kappa}, and at constant temperature
the right-hand side reduces to the term $-\kappa_n\partial^l\alpha$ of
Ref.~\cite{Capellino2022HQDiffusionFluid}. No transport coefficient changes; what the reduction
discards is the inertial term, the flow-gradient and dilution terms, and the temperature part of the
pressure gradient.

\subsection{Second moment}
\label{app:second-moment}

\textit{Collision moment.}
With the weight $k^lk^m$ and \cref{eq:app-FDR}, the drag piece of $C[f]$ gives
\begin{equation}
-\frac{\kappa}{T}\int\!dK\,k^lk^mf=-\frac{\kappa}{T}\,\mathcal{M}^{lm},
\label{eq:app-2nd-drag}
\end{equation}
and the diffusion piece gives
\begin{equation}
\kappa\,\delta^{lm}\int\!dK\,E_kf=\kappa\,\delta^{lm}\,n.
\label{eq:app-2nd-diff}
\end{equation}
With $\mathcal{M}^{lm}=P_Q\delta^{lm}+\delta\mathcal{M}^{lm}$ and $P_Q=Tn$, the equilibrium parts cancel exactly. Both sides are transverse in both indices, so
\begin{equation}
\Del^\mu{}_\alpha\Del^\nu{}_\beta\int\!dK\,k^\alpha k^\beta\,C[f]
=-\frac{\kappa}{T}\,\delta\mathcal{M}^{\mu\nu}=-\frac{2T}{\Ds}\,\delta\mathcal{M}^{\mu\nu}.
\label{eq:app-C2}
\end{equation}
The isotropic Fokker--Planck kernel relaxes the whole off-equilibrium second moment, shear and
bulk alike, at the single rate $2T/\Ds$.

\textit{Streaming moment.}
On $f_{0,k}+\delta f_k$ the third moment $S_Q^{\lambda\mu\nu}=\int dK\,k^\lambda k^\mu k^\nu f$ is
\cref{eq:S3}: the equilibrium part gives the $I_{30}$ and $I_{31}$ terms, the rank-1 term of
$\delta f_k$ the $I_{41}/P_Q$ and $I_{42}/P_Q$ terms, the rank-2 term the coefficient $I_{52}/I_{42}$ of $\pi_Q^{\mu\nu}$, and
the bulk term the coefficient
$a_2\bigl(5I_{52}-3I_{31}^2/I_{10}\bigr)
 = \tfrac52\,I_{52}/I_{42}-\tfrac32\,I_{31}/P_Q$ of $\Pi_Q\Delta^{\mu\nu}$.

The doubly projected divergence
$\mathcal{P}^{\mu\rho}\equiv\Del^\mu{}_\alpha\Del^{\rho}{}_\beta\nabla_\lambda S_Q^{\lambda\alpha\beta}$ is
computed one group of terms at a time. The $I_{30}$ term drops out under the projection. The
$I_{31}$ terms give
\begin{equation}
\mathcal{P}^{\mu\rho}_{31}
=\Del^{\mu\rho}\bigl(\Dop I_{31}+\tfrac{5}{3}I_{31}\theta\bigr)+2I_{31}\,\sigma^{\mu\rho},
\label{eq:app-P31}
\end{equation}
the $I_{41}$ terms
\begin{equation}
\mathcal{P}^{\mu\rho}_{41}
=\frac{I_{41}}{P_Q}\bigl(a^\mu\nu^{\rho}+a^{\rho}\nu^\mu\bigr),
\label{eq:app-P41}
\end{equation}
the $I_{42}$ terms, with $q\equiv I_{42}/P_Q=I_{31}/n$,
\begin{equation}
\begin{aligned}
\mathcal{P}^{\mu\rho}_{42}
&=q\Bigl[\Del^\mu{}_\alpha\Del^{\rho}{}_\beta\bigl(\nabla^\alpha\nu^\beta+\nabla^\beta\nu^\alpha\bigr)
 +\Del^{\mu\rho}\nabla_\lambda\nu^\lambda\\
&\qquad+a^\mu\nu^{\rho}+a^{\rho}\nu^\mu\Bigr]
 +\nu^{\rho}\nabla^{\langle\mu\rangle} q+\nu^\mu\nabla^{\langle\rho\rangle} q\\
&\quad+\Del^{\mu\rho}\,\nu^\lambda\nabla_\lambda q,
\end{aligned}
\label{eq:app-P42}
\end{equation}
and the $I_{52}/I_{42}$ terms, with $h_2\equiv I_{52}/I_{42}$,
\begin{equation}
\begin{aligned}
\mathcal{P}^{\mu\rho}_{52}
&=h_2\,\Del^\mu{}_\alpha\Del^{\rho}{}_\beta\Dop\pi_Q^{\alpha\beta}
 +\pi_Q^{\mu\rho}\bigl(h_2\theta+\Dop h_2\bigr)\\
&\quad+h_2\bigl(\pi_Q^{\lambda\rho}\nabla_\lambda u^\mu
 +\pi_Q^{\lambda\mu}\nabla_\lambda u^{\rho}\bigr).
\end{aligned}
\label{eq:app-P52}
\end{equation}
The bulk term gives \cref{eq:app-P31} with $I_{31}\to h_\Pi\Pi_Q$.
In each group the derivative acting on a $u$ gives the acceleration and expansion terms, the
derivative acting on the coefficient gives its gradient, and the derivative acting on $\nu^\mu$ or
$\delta\mathcal{M}^{\mu\nu}$ gives the Navier--Stokes term and the relaxation term.

\textit{Result.}
Equating $\mathcal{P}^{\mu\rho}_{31}+\mathcal{P}^{\mu\rho}_{41}+\mathcal{P}^{\mu\rho}_{42}+\mathcal{P}^{\mu\rho}_{52}$ and the bulk term
with \cref{eq:app-C2}, multiplying by $\Ds/2T$ and splitting $\delta\mathcal{M}^{\mu\nu}$ into its
traceless and trace parts, \cref{eq:shear-bulk-split}, gives
\begin{align}
&\tau_\pi\,\Del^{\mu\rho}_{\alpha\beta}\Dop\pi_Q^{\alpha\beta} + \pi_Q^{\mu\rho}
+ \tau_\pi\Bigl[\Bigl(\tfrac{5}{3}\theta+\Dop\ln\frac{I_{52}}{I_{42}}\Bigr)\pi_Q^{\mu\rho} \notag\\
&\qquad + 2\pi_Q^{\lambda\langle\mu}\sigma^{\rho\rangle}{}_\lambda
       + 2\pi_Q^{\lambda\langle\mu}\omega_\lambda{}^{\rho\rangle}\Bigr] \notag\\
&\quad = -2\eta_Q\,\sigma_{(\nu)}^{\mu\rho} - \taun P_Q\,\sigma^{\mu\rho}
  - 2\tau_\Pi\,\Pi_Q\,\sigma^{\mu\rho} \notag\\
&\qquad - \frac{\Ds}{T}\Bigl(M^2+\frac{6I_{31}}{n}\Bigr)a^{\langle\mu}\nu^{\rho\rangle}
  - \frac{\Ds}{T}\,\nu^{\langle\mu}\nabla^{\rho\rangle}\frac{I_{31}}{n},
\label{eq:app-consistent-piQ}\\[2pt]
&\tau_\Pi\,\Dop\Pi_Q + \Pi_Q
+ \tau_\Pi\Bigl(\tfrac{5}{3}\theta+\Dop\ln h_\Pi\Bigr)\Pi_Q
+ \tfrac{2}{3}\tau_\pi\,\pi_Q^{\alpha\beta}\sigma_{\alpha\beta} \notag\\
&\quad = -\tfrac{5}{3}\eta_Q\,\theta_{(\nu)}
  - \frac{\taun P_Q}{2}\Bigl[\Dop\ln I_{31} + \tfrac{5}{3}\theta\Bigr] \notag\\
&\qquad - \frac{\Ds}{3T}\Bigl(M^2+\frac{5I_{31}}{n}\Bigr)a_\mu\nu^\mu
  - \frac{5\Ds}{6T}\,\nu^\mu\nabla_\mu\frac{I_{31}}{n},
\label{eq:app-consistent-PiQ}
\end{align}
where $\sigma^{\mu\nu}$, $\omega^{\mu\nu}=(\nabla^{\langle\mu\rangle}u^\nu-\nabla^{\langle\nu\rangle}u^\mu)/2$,
$a^\mu$ and $\theta$ are those of the background fluid, $\sigma_{(\nu)}^{\mu\nu}$ and
$\theta_{(\nu)}$ are the shear and the divergence of $\nu^\mu$ as in \cref{eq:extended-piQ,eq:extended-PiQ},
and the vorticity vanishes for the flow of \cref{app:geometry}.
The source $\Dop\ln I_{31}$ is not independent of $\theta_{(\nu)}$. Number conservation,
\cref{eq:extended-conservation}, gives
$\Dop\alpha=-\theta-\theta_{(\nu)}/n-(\partial\ln n/\partial T)\,\Dop T$, and
$\Dop\ln I_{31}=\Dop\alpha+(\partial\ln I_{31}/\partial T)\,\Dop T$. The second term on the
right of \cref{eq:app-consistent-PiQ} therefore contains $+\eta_Q\theta_{(\nu)}$, and the net
coefficient of $\theta_{(\nu)}$ is $\zeta_Q=\tfrac{2}{3}\eta_Q$. The transport coefficients are
\begin{align}
\tau_\pi &= \frac{\Ds I_{52}}{2TI_{42}} = \frac{\Ds z}{2}\frac{K_4(z)}{K_3(z)},
\label{eq:app-taupi}\\
\eta_Q &= \frac{\Ds I_{42}}{2TP_Q} = \frac{\Ds Tz}{2}\frac{K_3(z)}{K_2(z)}
        = \frac{T\taun}{2},\\
\tau_\Pi &= \frac52\tau_\pi - \frac34\taun
          = \frac{\Ds z}{2}\left(\frac52\frac{K_4(z)}{K_3(z)}
            - \frac32\frac{K_3(z)}{K_2(z)}\right),\\
\zeta_Q &= \frac23\eta_Q .
\label{eq:app-tc-second}
\end{align}

\textit{Homogeneous reduction.}
In the local rest frame of a homogeneous fluid at constant temperature, number conservation gives
$\partial_t\alpha=-\partial_i\nu^i/n$, and
\cref{eq:app-consistent-piQ,eq:app-consistent-PiQ} reduce to
\begin{align}
\tau_\pi\,\partial_t\pi_Q^{lm}+\pi_Q^{lm}&=-2\eta_Q\,\sigma^{lm}_{(\nu)},
\label{eq:app-piQ}\\
\tau_\Pi\,\partial_t\Pi_Q+\Pi_Q&=-\zeta_Q\,\theta_{(\nu)},
\label{eq:app-PiQ}
\end{align}
whose covariant forms are \cref{eq:extended-piQ,eq:extended-PiQ} with the coefficients of
\cref{eq:secondmom-coefs}. Their right-hand sides are the traceless and trace parts of the Navier--Stokes target
\begin{equation}
\delta\mathcal{M}_\mathrm{NS}^{lm}
= -\bigl[\,2\eta_Q\,\sigma^{lm}_{(\nu)}
 +\tfrac{2}{3}\eta_Q\,\delta^{lm}\,\theta_{(\nu)}\,\bigr].
\label{eq:app-dMNS}
\end{equation}
The reduction discards the couplings to the background flow and the
sources proportional to $\nu^\mu$ and to the background shear.
\subsection{Symmetry-reduced equations used in the numerical implementation}
\label{app:symmetry-reduced}

Under boost invariance and azimuthal symmetry,
\begin{align}
\partial_\phi X = 0,\qquad \partial_{\eta_s} X = 0,\\
u^\mu = (u^\tau,u^r,0,0),\qquad u^\tau = \sqrt{1+(u^r)^2},
\label{eq:app-symmetry-assumptions}
\end{align}
for any field $X(\tau,r)$. The conserved-current equation reduces to
\begin{equation}
\frac{1}{\tau}\,\partial_\tau(\tau J^\tau)
+ \frac{1}{r}\,\partial_r(r J^r) = 0.
\label{eq:app-current-conservation}
\end{equation}
The spatial symmetric traceless projector and the shear tensor are
\begin{equation}
\begin{aligned}
\Del^{\mu\nu}_{\alpha\beta}
&=\tfrac{1}{2}\bigl(\Del^\mu{}_\alpha\Del^\nu{}_\beta
                   +\Del^\mu{}_\beta\Del^\nu{}_\alpha\bigr)
 -\tfrac{1}{3}\Del^{\mu\nu}\Del_{\alpha\beta},\\
\sigma^{\mu\nu}
&=\Del^{\mu\nu}_{\alpha\beta}\nabla^\alpha u^\beta.
\end{aligned}
\label{eq:app-shear-def}
\end{equation}
Under these symmetries $\pi_Q^{\mu\nu}$ is diagonal in the local-rest-frame spatial block
with eigenvalues $\pi_Q{}^r{}_r$, $\pi_Q{}^\phi{}_\phi$ and
$\pi_Q{}^\eta{}_\eta=-\pi_Q{}^r{}_r-\pi_Q{}^\phi{}_\phi$:
\begin{equation}
\pi_Q^{\mu\nu}
=\begin{pmatrix}
(u^r)^2\pi_Q{}^r{}_r & u^\tau u^r\pi_Q{}^r{}_r & 0 & 0 \\
u^\tau u^r\pi_Q{}^r{}_r & (u^\tau)^2\pi_Q{}^r{}_r & 0 & 0 \\
0 & 0 & \pi_Q{}^\phi{}_\phi/r^2 & 0 \\
0 & 0 & 0 & \pi_Q{}^\eta{}_\eta/\tau^2
\end{pmatrix}.
\label{eq:app-piQ-components}
\end{equation}
The implementation evolves $n$, $\nu^r$, $\Pi_Q$, $\pi_Q{}^r{}_r$ and $\pi_Q{}^\phi{}_\phi$
via the symmetry-reduced forms of
\crefrange{eq:consistent-nu}{eq:S3} and \cref{eq:extended-conservation}.

\section{Charm freeze-out spectrum}
\label{app:spectrum}
Carrying out the momentum-azimuth ($\phi_p$) and space-time-rapidity ($\eta_s$) integrals of the Cooper--Frye integral on the boost-invariant, azimuthally symmetric freeze-out surface gives the semi-analytic expressions below. Throughout, $u^\tau=\sqrt{1+(u^r)^2}$, $v^r\equiv u^r/u^\tau$, $\alpha=\mu/T$, and the modified Bessel functions $K_n$ and $I_n$ take the arguments $u^\tau m_T/T$ and $u^r p_T/T$ respectively, with $m_T=\sqrt{M^2+p_T^2}$. Parametrizing the isotherm by $\lambda$, we report the integral of the equilibrium part, the diffusion correction contribution, and the \textit{cap} contributions for the charm quarks located outside the freeze-out surface at the initialization time,
\begin{widetext}
\begin{align}
\frac{dN^{(0)}}{d^2p_T}&=\frac{g}{2\pi^2}\!\int\!d\lambda\;\tau r\,e^{\alpha}
\bigl[-\partial_\lambda r\;m_T K_1 I_0+\partial_\lambda\tau\;p_T K_0 I_1\bigr], \label{eq:cf-3d-eq}\\[3pt]
\frac{dN^{(\delta)}}{d^2p_T}&=-\frac{g}{2\pi^2 T}\!\int\!d\lambda\;\tau r\,e^{\alpha}\,\frac{\nu^r}{n}
\Bigl\{\, m_T\,\partial_\lambda r\bigl[p_T K_1 I_1-m_T\,v^r\,\tfrac12(K_0{+}K_2)\,I_0\bigr] \nonumber\\
&\hspace{9.5em}
+\,p_T\,\partial_\lambda\tau\bigl[m_T\,v^r\,K_1 I_1-p_T\,\tfrac12(I_0{+}I_2)\,K_0\bigr]\Bigr\}, \label{eq:cf-3d-deltaf}\\[3pt]
\frac{dN^{\mathrm{cap}}}{d^2p_T}&=\frac{g}{2\pi^2}\,\tau_0\!\int_{r_\mathrm{fo}(\tau_0)}^{\infty}\!dr\;r\,e^{\alpha}\,
m_T K_1 I_0\,\Bigr|_{\tau=\tau_0}, \label{eq:cf-3d-cap}
\end{align}
\end{widetext}
their sum being the total spectrum.

The second-moment curve of \cref{fig:freezeout-spectra-3dcf} adds to $f_0+\delta f_1$ the bulk and shear correction. It reads
\begin{align}
\delta f_{2,k}=a_2\,f_{0,k}\Big[&\pi_{Q\,\mu\nu}k^{\langle\mu}k^{\nu\rangle} \nonumber\\
&+\Pi_Q\Bigl(\Delta_{\mu\nu}k^\mu k^\nu-\frac{3I_{31}}{I_{10}}\Bigr)\Big],
\label{eq:deltaf2}
\end{align}
with $a_2=1/(2I_{42})$ of \cref{eq:app-deltaF}. Both terms are those of \cref{eq:app-deltaF}. The bulk term keeps the density constant, \begin{equation}
    \int dK\,E_k\,(f_0+\delta f_2)= n\,,
\end{equation} and it returns the bulk viscous pressure, \begin{equation}
    \frac13\int dK\,\Delta_{\mu\nu}k^\mu k^\nu\,\delta f_2=\Pi_Q\,,
\end{equation} fixing its coefficient to $a_2=1/(5I_{42}-3TI_{31})$, with
\begin{equation}
    I_{31}=T(\varepsilon_Q+P_Q)\,,\qquad I_{42}=T^2(\varepsilon_Q+P_Q)\,.
\end{equation}

The $\eta_s$ and $\phi_p$ integrals then give, on the isotherm,
\begin{widetext}
\begin{align}
\frac{dN^{(\delta_2)}}{d^2p_T}&=\frac{g}{8\pi^2}\!\int\!d\lambda\;\tau r\,e^{\alpha}
\Bigl\{\mathcal{A}_r\,\mathcal{S}_r+\mathcal{A}_\phi\,\mathcal{S}_\phi+\mathcal{A}_\eta\,\mathcal{S}_\eta
+4\mathcal{A}_0\bigl[\partial_\lambda\tau\;p_T K_0 I_1-\partial_\lambda r\;m_T K_1 I_0\bigr]\Bigr\}, \label{eq:cf-3d-deltaf2}\\[3pt]
\mathcal{S}_r&=(u^\tau)^2p_T^2\bigl[\partial_\lambda\tau\;p_T K_0(3I_1{+}I_3)-2\,\partial_\lambda r\;m_T K_1(I_0{+}I_2)\bigr] \nonumber\\
&\quad-4u^\tau u^r p_T m_T\bigl[\partial_\lambda\tau\;p_T K_1(I_0{+}I_2)-\partial_\lambda r\;m_T(K_0{+}K_2)I_1\bigr] \nonumber\\
&\quad+(u^r)^2m_T^2\bigl[2\,\partial_\lambda\tau\;p_T(K_0{+}K_2)I_1-\partial_\lambda r\;m_T(3K_1{+}K_3)I_0\bigr], \nonumber\\[3pt]
\mathcal{S}_\phi&=p_T^2\bigl[\partial_\lambda\tau\;p_T K_0(I_1{-}I_3)-2\,\partial_\lambda r\;m_T K_1(I_0{-}I_2)\bigr], \nonumber\\[3pt]
\mathcal{S}_\eta&=m_T^2\bigl[2\,\partial_\lambda\tau\;p_T(K_2{-}K_0)I_1-\partial_\lambda r\;m_T(K_3{-}K_1)I_0\bigr], \nonumber
\end{align}
\end{widetext}
with $\mathcal{A}_i=a_2(\pi_Q{}^i{}_i+\Pi_Q)$ for $i\in\{r,\phi,\eta\}$, $\pi_Q{}^i{}_i$ the rest-frame eigenvalues of \cref{eq:app-piQ-components}, and $\mathcal{A}_0=-3a_2\Pi_Q I_{31}/I_{10}=-3\Pi_Q/(2P_Q)$. \Cref{eq:cf-3d-deltaf2} is the $\delta f_2$ contribution alone. The $f_0 + \delta f_1 +\delta f_2$ curve in \cref{fig:freezeout-spectra-3dcf} is the sum of \cref{eq:cf-3d-eq,eq:cf-3d-deltaf,eq:cf-3d-cap,eq:cf-3d-deltaf2}.
The Langevin spectrum is evaluated on the same surface, with the full phase-space distribution of the ensemble in place of $f_0+\delta f$.

\section{Validation of LangevInMedium}
\label{app:lang_validation}
This appendix validates the Langevin integrator. By the fluctuation-dissipation relation the stationary solution of the Langevin equation is, for classical statistics and up to normalization, the Maxwell--J\"uttner distribution
\begin{equation}
    f({\bf k}) \propto e^{-\sqrt{M^2 + k^2}/T}\,.
\end{equation}
We check that the simulation reaches it.
The validation runs evolve all three momentum components, as done in the simulations of the main part, and are compared with the three-dimensional Maxwell--J\"uttner distribution.

\begin{figure*}[!t]
    \centering
    \includegraphics[width=0.98\textwidth]{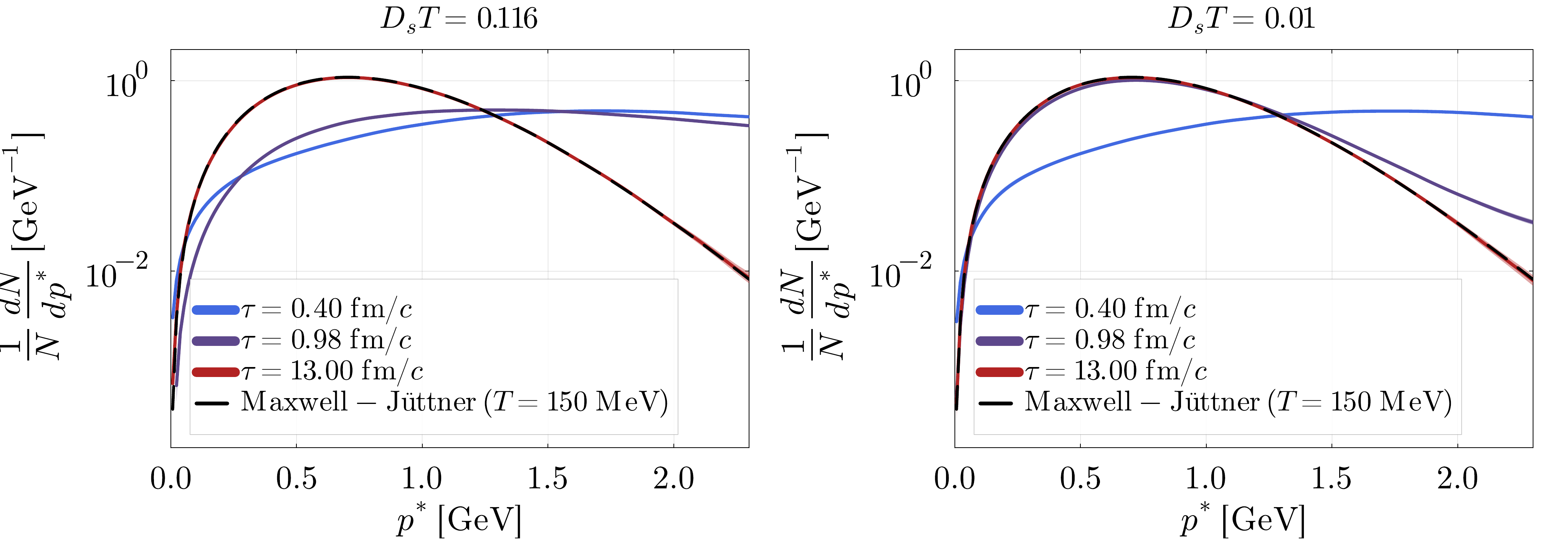}
    \caption{Static bath, $T=150$~MeV, $u^r\equiv0$, for $\Ds T=0.116$ (left) and $\Ds T=0.01$ (right). Solid: rest-frame momentum distributions at the times shown; $\tau=0.4$~fm/$c$ is the initial condition. Bands: $1\sigma$ statistical error of the Langevin runs. Black dashed: Maxwell--J\"uttner, $f\propto p^{\ast 2} e^{-\sqrt{M^2+p^{\ast 2}}/T}$.}
    \label{fig:lang_static}
\end{figure*}

We first look at a static bath: $T=150$~MeV, uniform in radius and time, with $u^r\equiv 0$ and no longitudinal expansion. We start $N=10^{6}$ heavy quarks at $\tau=0.4~\mathrm{fm}/c$ from a hard, non-thermal momentum distribution, the FONLL spectrum of \cref{sec:numericalsetup} with $p^{*}_z=0$ (\cref{app:pzinit}), and evolve them to $\tau=13~\mathrm{fm}/c$ with a step $\Delta\tau=10^{-4}~\mathrm{fm}/c$. \Cref{fig:lang_static} shows the momentum distribution at three times, for $\Ds T=0.116$, the constant prescription used throughout this work, and for the roughly ten times smaller $\Ds T=0.01$. The distribution relaxes towards the Maxwell--J\"uttner curve. It relaxes faster for the smaller $\Ds T$, as it must, since $\taun\propto \Ds$. For $\Ds T=0.116$, the system is visibly equilibrated at $\tau = 13~\mathrm{fm}/c$, but still far from equilibration at $\tau = 0.98~\mathrm{fm}/c$. For $\Ds T=0.01$ on the other hand, the system equilibrates much faster, and $\langle p^{*2}\rangle$ is within $0.5\%$ of the equilibrium value from $\tau\approx1.5~\mathrm{fm}/c$ on.

\begin{figure*}[!t]
    \centering
    \includegraphics[width=0.98\textwidth]{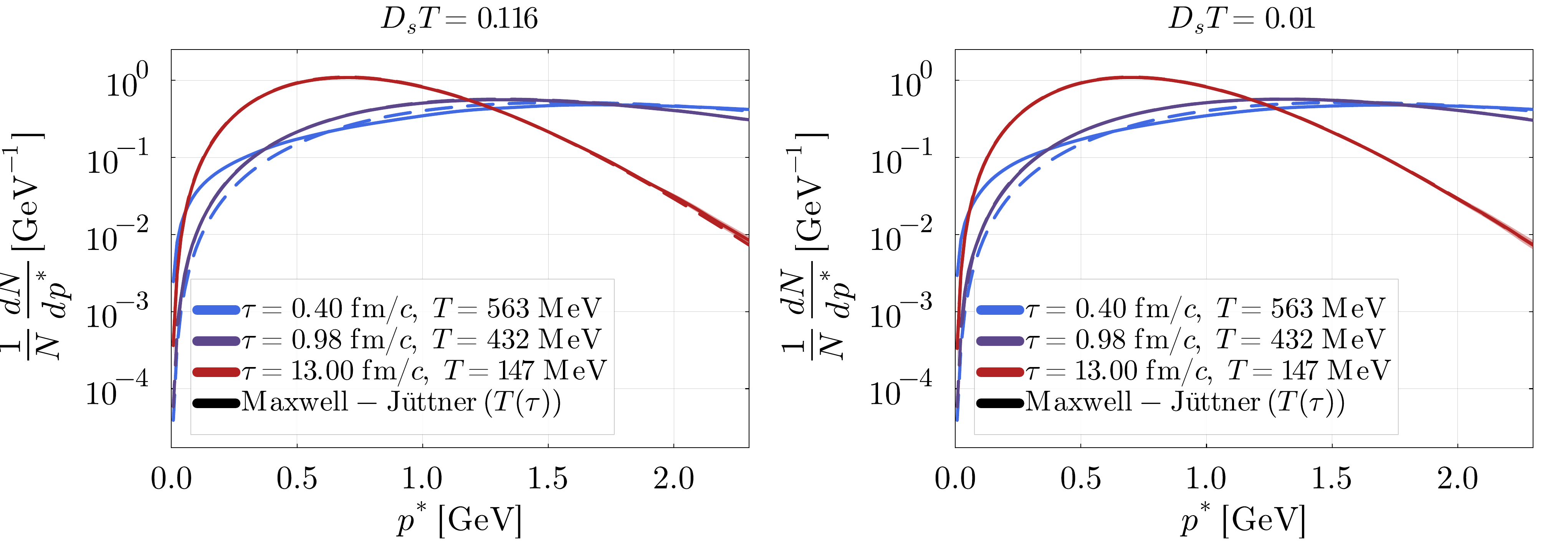}
    \caption{As \cref{fig:lang_static}, for a Bjorken bath cooling along a realistic central curve $T(\tau)$, $u^r\equiv0$. Each dashed curve is the Maxwell--J\"uttner distribution at the $T(\tau)$ in the legend.}
    \label{fig:lang_bjorken}
\end{figure*}

Secondly, we look at a Bjorken flow bath. The temperature follows a realistic cooling curve $T(\tau)$, homogeneous in the transverse plane, and the transverse flow is off, $u^r\equiv 0$. The bath cools from $T=563$~MeV at $\tau=0.4~\mathrm{fm}/c$ to $T=147$~MeV at $\tau=13~\mathrm{fm}/c$, a few percent below the center of the background of \cref{sec:numericalsetup}. The ensemble is initialized as above. \Cref{fig:lang_bjorken} shows the momentum distribution at several times for the same two transport coefficients. As in the static bath, the heavy quarks approach kinetic equilibrium on the timescale set by the transport coefficient. The difference is that the target moves: the Maxwell--J\"uttner distribution is evaluated at the instantaneous $T(\tau)$. For $\Ds T=0.01$ the ensemble follows the J\"uttner distribution closely, because relaxation is fast enough to keep up with the cooling. For $\Ds T=0.116$ the picture is similar, but the high-momentum tail lags behind the local equilibrium, because relaxation there is slower than the cooling.

\section{Impact of the \texorpdfstring{$c_M$}{cM} feedback term}
\label{app:closure-operator}

\begin{figure}[tbp]
\centering
\includegraphics[width=0.9\linewidth]{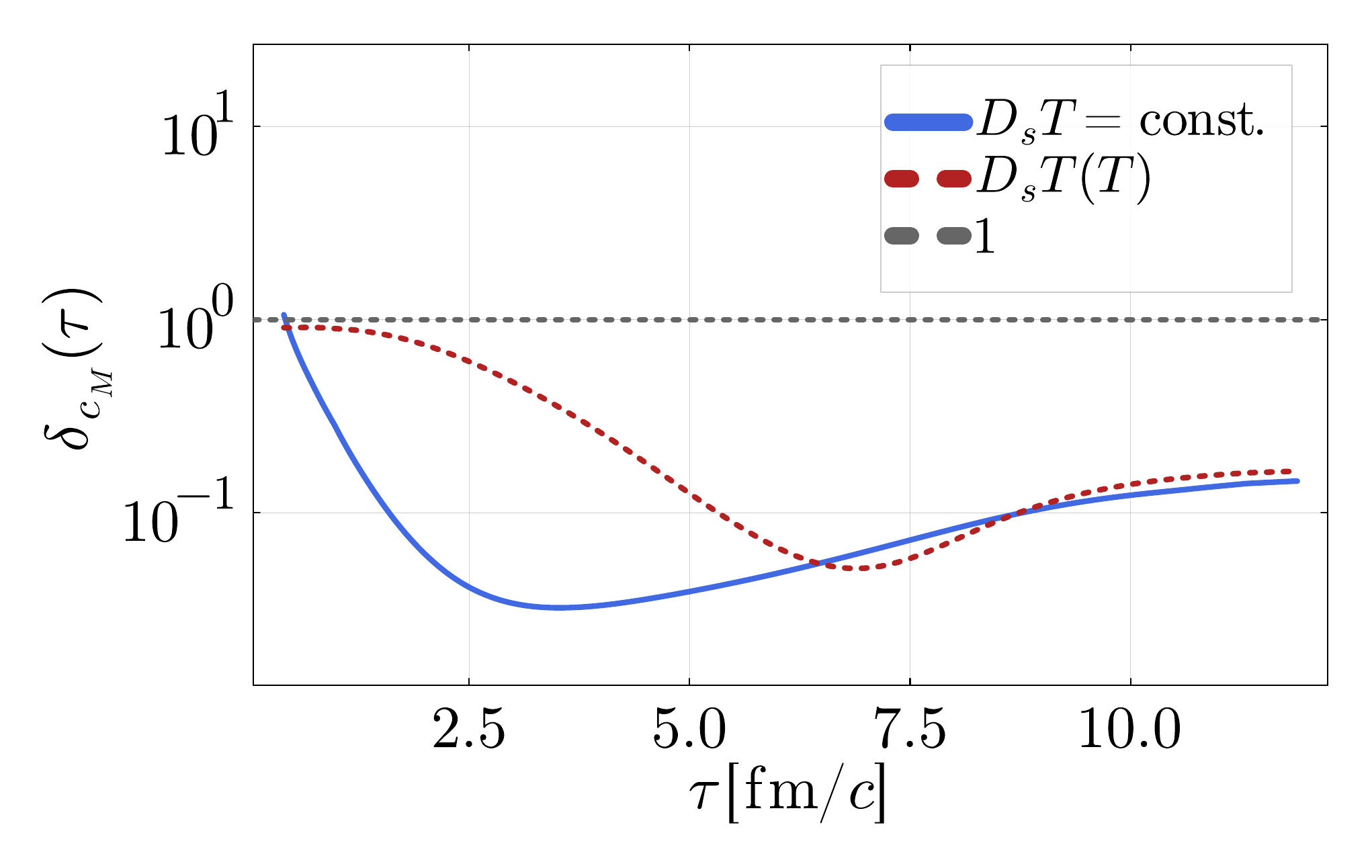}
\caption{Feedback ratio $\delta_{c_M}(\tau)$, the full second-moment feedback over the full pressure-gradient term, for constant and linear $\Ds T$, over $0 \leq r \leq r_{\mathrm{fo}}(\tau)$.}
\label{fig:appendix-closure-operator}
\end{figure}

To see how much a nonzero $c_M$ would change the first-moment equation, we compare the two terms on the right of \cref{eq:consistent-nu-full} over the active region $0 \leq r \leq r_{\mathrm{fo}}(\tau)$. Both are taken in full. The diagnostic, plotted in \cref{fig:appendix-closure-operator}, is
\begin{equation}
\delta_{c_M}(\tau)
=
\frac{\int_0^{r_{\mathrm{fo}}(\tau)} dr\, r\tau\,
\left|\mathcal{O}_{c_M}^r\right|}
{\int_0^{r_{\mathrm{fo}}(\tau)} dr\, r\tau\,
\left|\mathcal{O}_{P}^r\right|},
\end{equation}
with
\begin{align}
\mathcal{O}_{P}^r &\equiv -\frac{\Ds}{T}\,\nabla^{\langle r\rangle} P_Q,\\
\mathcal{O}_{c_M}^r &\equiv - c_M\,\Del^r{}_{\alpha}\,\nabla_\beta\,\delta\mathcal{M}^{\alpha\beta}.
\end{align}
The pressure-gradient term contains the full gradient of \cref{eq:app-gradP0}. The feedback is the full covariant divergence. With radial symmetry the latter reads
\begin{equation}
\begin{aligned}
\Del^r{}_{\alpha}\nabla_\beta\,\delta\mathcal{M}^{\alpha\beta}
 &= u^ru^\tau\partial_\tau\zeta + (u^\tau)^2\partial_r\zeta\\
 &\quad + \bigl(u^r\partial_ru^r+u^\tau\partial_\tau u^r\bigr)\zeta\\
 &\quad + (u^\tau)^2\,\frac{\pi_Q{}^r{}_r-\pi_Q{}^\phi{}_\phi}{r}\\
 &\quad + u^ru^\tau\,\frac{2\pi_Q{}^r{}_r+\pi_Q{}^\phi{}_\phi}{\tau},
\end{aligned}
\label{eq:app-cm-divergence}
\end{equation}
with $\zeta=\pi_Q{}^r{}_r+\Pi_Q$.

Both use the second moments of \cref{eq:consistent-m2}, started from the initial condition of \cref{sec:numericalsetup}. A value of $\delta_{c_M} \approx 1$ means that the importance of the second-moment equation is of the same order as that of the first moment. For both prescriptions the initial value is of order one. For the constant $\Ds T$ prescription this value decays rapidly, showing the fast relaxation, and rendering the second-moment contributions small very quickly. The linear prescription, however, shows that the second moments stay systematically more relevant over a longer time period, reflecting the slower relaxation.

\section{Initialization of the Langevin ensemble}
\label{app:pzinit}\label{app:sampling}
\begin{figure}[!htbp]
\centering
\includegraphics[width=\linewidth]{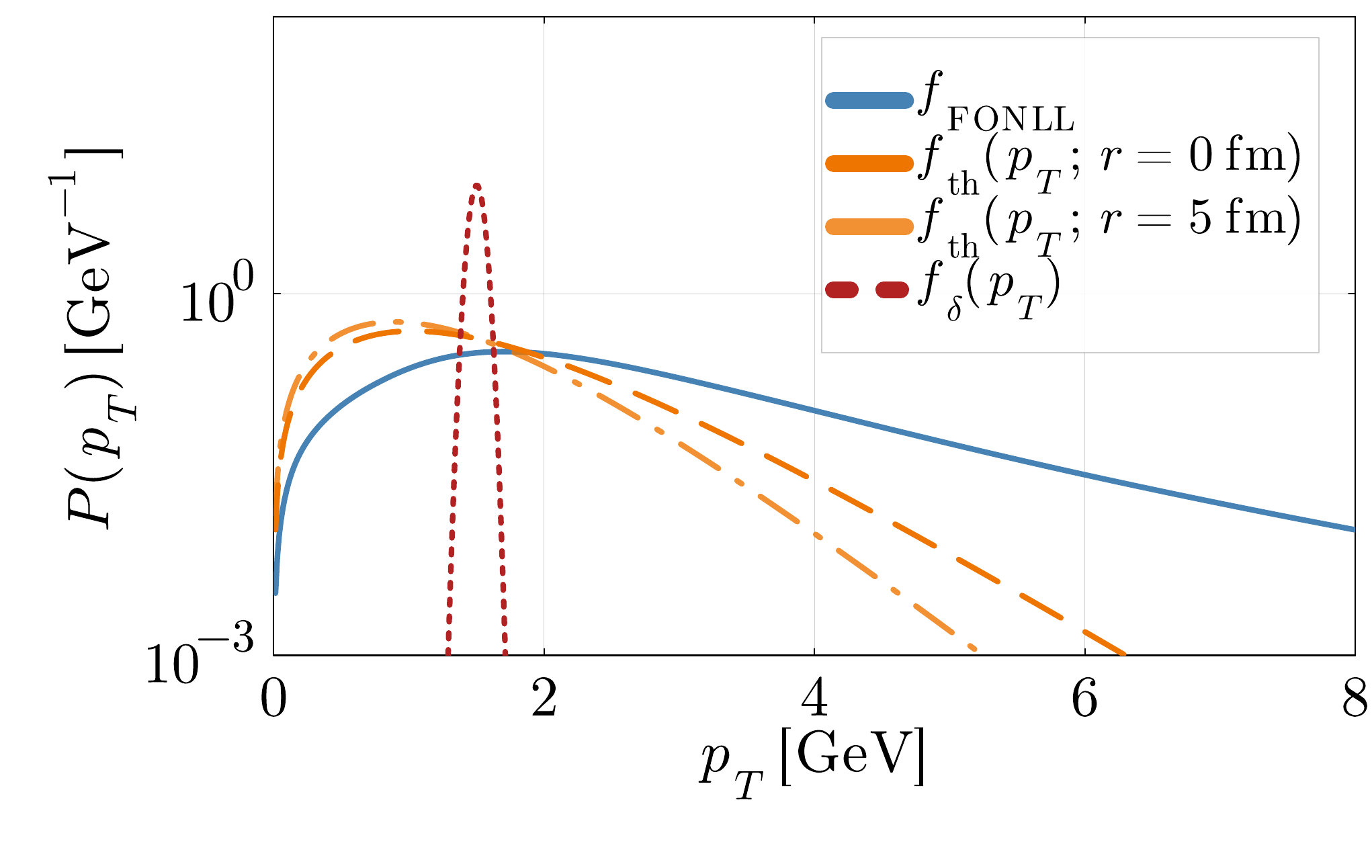}
\caption{Sampling distributions $P(p_T;r)$: FONLL, narrow Gaussian ($p_0=1.5$~GeV, $\sigma_p=0.05$~GeV), and local thermal at $T(r,\tau_0)$ for $r=0$ and $5$~fm.}
\label{fig:appendix-initial-momentum-profiles}
\end{figure}

The initial conditions fix the transverse momenta of the ensemble. What is sampled is the probability density of drawing a heavy quark with transverse momentum $p_T$ at radius $r$,
\begin{equation}
P(p_T;r)=\frac{p_T\,f(p_T;r)}{\int_0^{\infty}dp_T'\,p_T'\,f(p_T';r)},
\end{equation}
where the factor $p_T$ is the two-dimensional measure. The longitudinal component is added as described below. \Cref{fig:appendix-initial-momentum-profiles} shows the normalized profiles. For FONLL and the narrow Gaussian the sampling distribution does not depend on $r$. The local-thermal one is a family of curves, one per radius, through $T(r,\tau_0)$.

All three fix only the transverse momentum. FONLL is a $p_T$ spectrum, and so are the two benchmarks. The longitudinal component has to be supplied separately, and the choice is a physical statement about the heavy quark at $\tau_0$.

Every ensemble in this work starts with $p^{*}_z=0$, zero longitudinal momentum in the local rest frame of the fluid at the initial surface. A heavy quark created at $t=z=0$ in a hard scattering and free-streaming to the initial surface arrives at a space-time rapidity $\eta_s$ equal to its momentum rapidity $y$. Its longitudinal momentum relative to the fluid comoving at that $\eta_s$ vanishes. The statement does not depend on $\tau_0$.

\section{The conserved density for constant-temperature and Bjorken backgrounds}
\label{app:ntau}

\begin{figure*}[tbp]
\centering
\begin{minipage}[t]{0.48\textwidth}
\centering
\includegraphics[width=\linewidth]{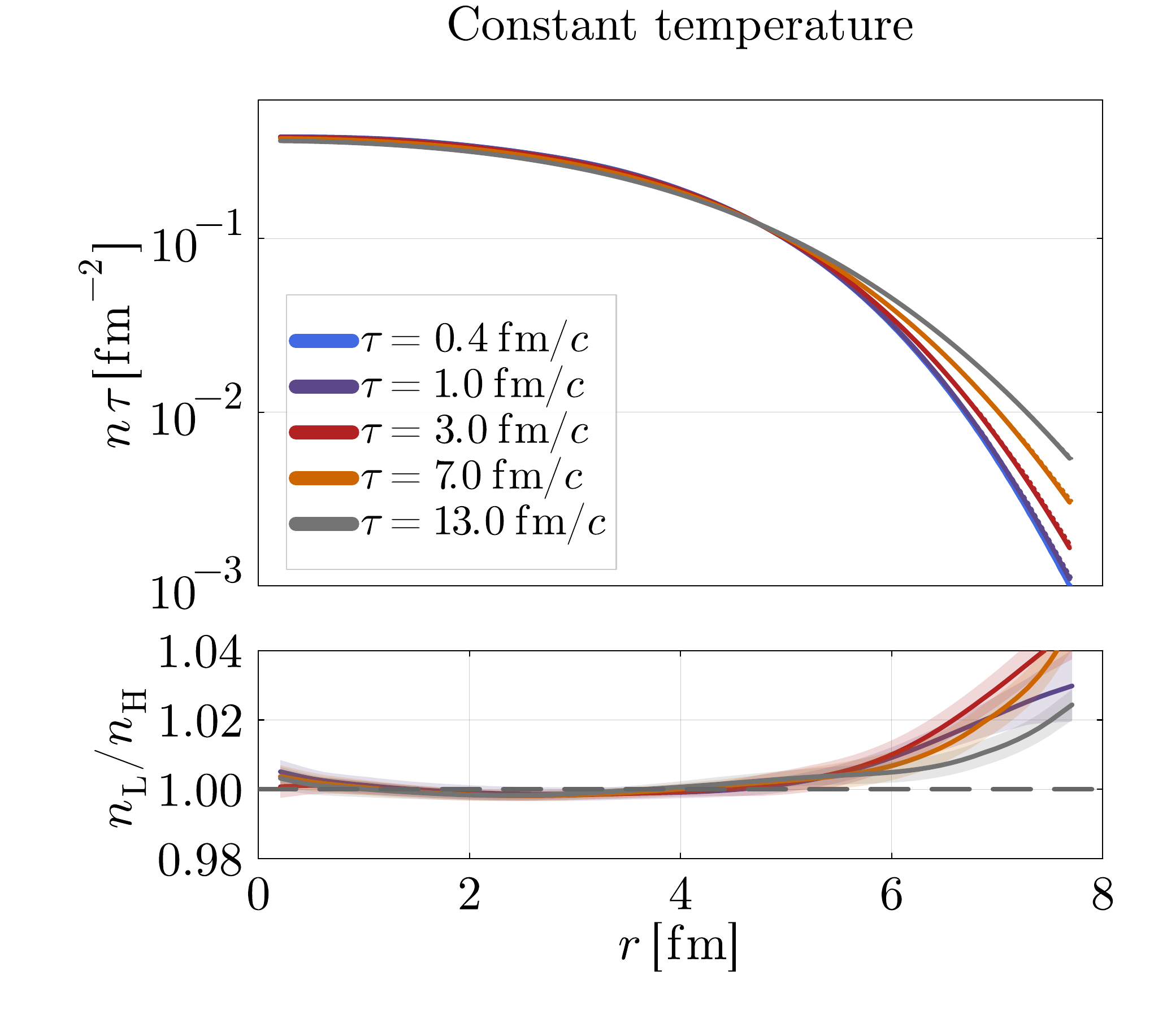}

\caption{Conserved density $n\tau$ on the constant-temperature background, $T=560$~MeV, $u^r\equiv0$. Hydrodynamics solid, Langevin dotted, Langevin-to-hydrodynamics ratio below. Bands: $1\sigma$ statistical error of the Langevin runs, in the ratio combined with the largest deviation of the data from the smoothed curve.}
\label{fig:ntau-static}
\end{minipage}\hfill
\begin{minipage}[t]{0.48\textwidth}
\centering
\includegraphics[width=\linewidth]{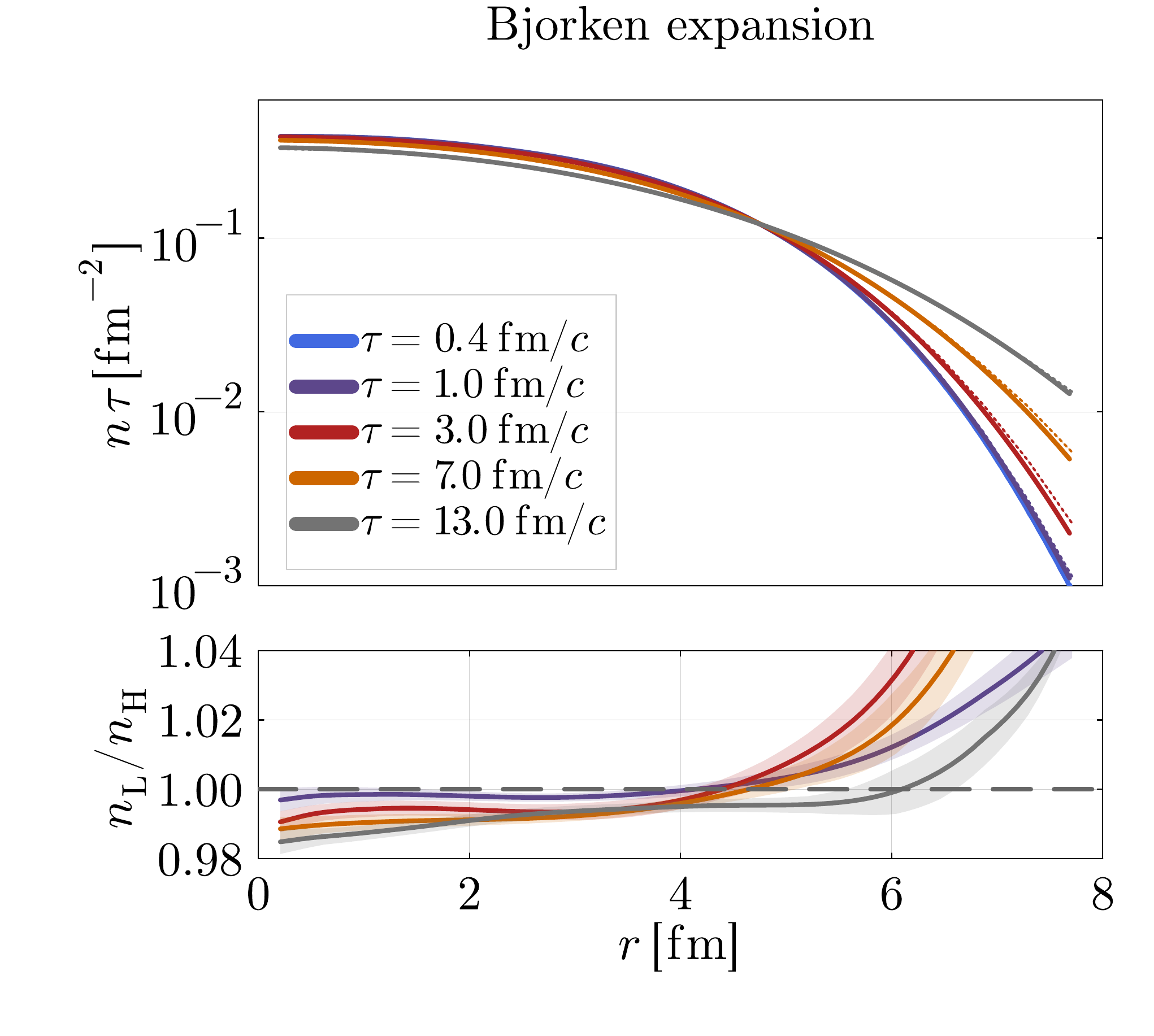}
\caption{As \cref{fig:ntau-static}, for the Bjorken background $T=T_0(\tau_0/\tau)^{1/3}$, $T_0=560$~MeV, $u^r\equiv0$.}
\label{fig:ntau-bjorken}
\end{minipage}
\end{figure*}

In Milne coordinates with $\sqrt{|g|}=r\tau$ the continuity equation reads $\partial_\tau n + n/\tau + r^{-1}\partial_r(r\nu^r)=0$. In the absence of diffusion it is therefore $n\tau$, not
$n$, that remains constant in time. The $n/\tau$ term comes from the metric. \Cref{fig:ntau-static,fig:ntau-bjorken} show the charm density evolution as a function of radius at different times, on a constant-temperature and a Bjorken background, respectively, initialized with $T_0=560$~MeV, with the Langevin-to-hydrodynamic ratio in the bottom panel. The band on the ratio is the $1\sigma$ statistical error of the Langevin runs, combined with the largest deviation of the data from the smoothed curve. Both cases use the constant $\Ds T=0.116$ and the FONLL initial momenta. In both cases the hydrodynamic and Langevin descriptions agree within a few percent in the interior, with a deviation building up at large radii where the hydrodynamic description is less accurate.

\section{Heavy-quark number, density and accumulated diffusion current on the freeze-out surface}
\label{app:fo-surface}
\subsection{Heavy-quark number on the freeze-out surface}

Given the scenario of an expanding QGP, the equilibration of the heavy quarks competes with the expansion, the growing flow, and the temperature gradients. The Langevin description keeps memory of the out-of-equilibrium initial momenta, which the hydrodynamic one integrates out. We therefore do not expect agreement at early times, but better agreement as the quarks equilibrate. In the following, we test this on the freeze-out surface.

\begin{figure}
\centering
\includegraphics[width=0.96\linewidth]{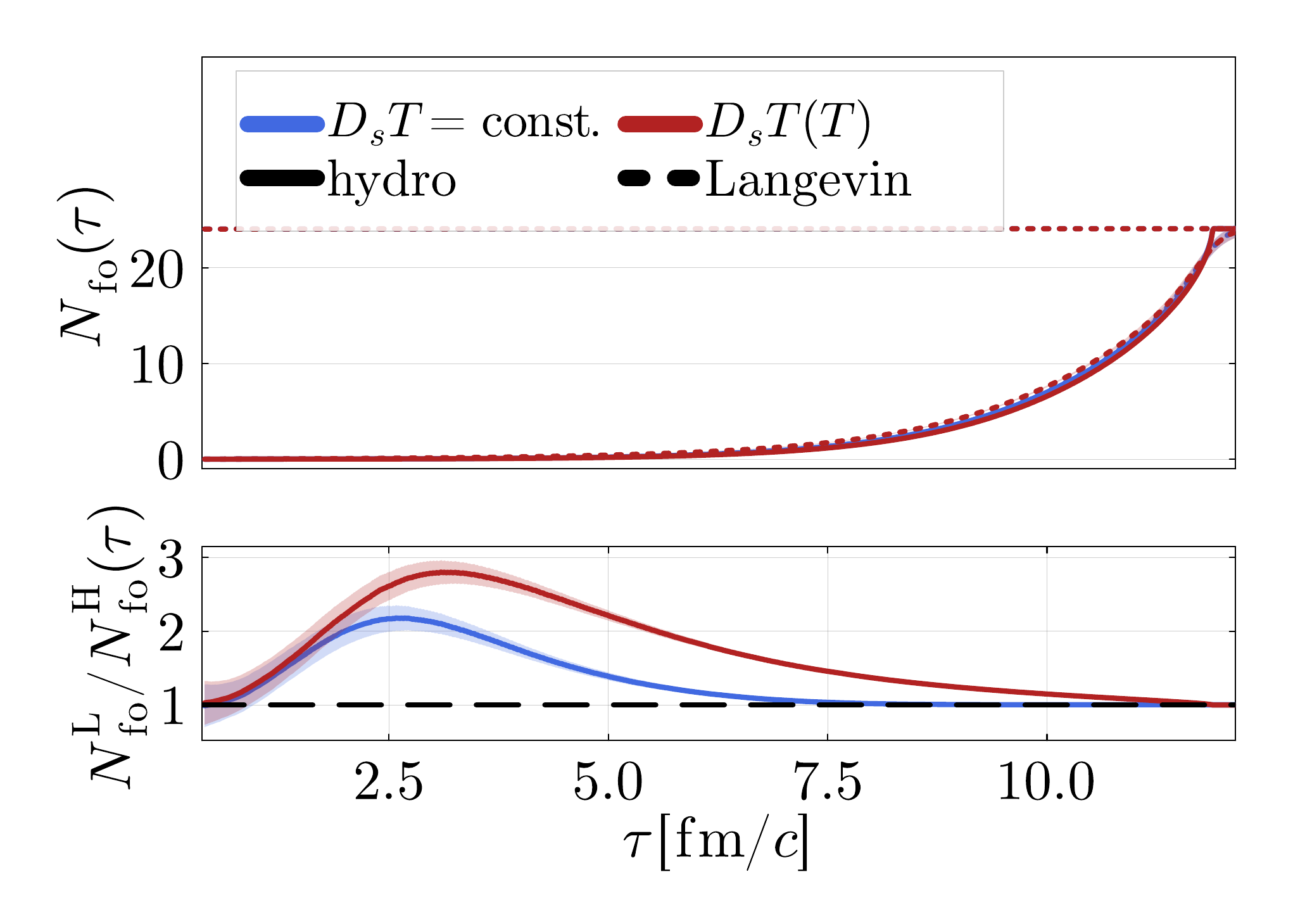}
\caption{Top: charm quarks frozen out by proper time $\tau$. Hydrodynamics solid, Langevin dotted; constant $\Ds T$ blue, linear $\Ds T(T)$ red; horizontal dotted: total. Bottom: Langevin-to-hydrodynamics ratio. Bands: $1\sigma$ statistical error of the Langevin runs, in the top panel combined with the scatter removed by the smoothing.}
\label{fig:frozen-particle-number-physical}
\end{figure}

The top panel of \cref{fig:frozen-particle-number-physical} shows the number of charm quarks that have crossed the freeze-out contour by the proper time $\tau$,
\begin{equation}
    N_{\rm fo}(\tau) = 2\pi\tau\int_{r_\mathrm{fo}(\tau)}^{r_\mathrm{max}}dr\,r\,J^\tau ,
\end{equation}
in hydrodynamics (solid) and Langevin (dotted). Blue is the constant $\Ds T$, red the linear $\Ds T(T)$. The horizontal dotted line is the total number. The bottom panel is the Langevin-to-hydrodynamics ratio $N^\mathrm{L}_\mathrm{fo}/N^\mathrm{H}_\mathrm{fo}$, with the dashed black representing the hydrodynamic reference. All curves start at zero and end at the total particle number. At early and intermediate times hydrodynamics freezes out fewer charm quarks than Langevin. The difference emerges in the dilute outermost region of the system, where \cref{fig:knudsen-physical} already showed that the hydrodynamic description is weakest. For both prescriptions, roughly $85\%$ of the charm quarks freeze out between $\tau=9$ and $12$~fm/$c$, the latest stages of the QGP evolution. The final observables therefore shall reflect that charm quarks have spent a long time in the medium and are approaching kinetic equilibrium.

\subsection{Equilibrium density on the freeze-out surface}
The key input to a spectrum calculation is the heavy-quark density on the freeze-out surface. We compare the hydrodynamic density with the Langevin runs from the three initial momentum distributions of \cref{sec:charge-density}.
\begin{figure*}[t]
\centering
\includegraphics[width=0.48\textwidth]{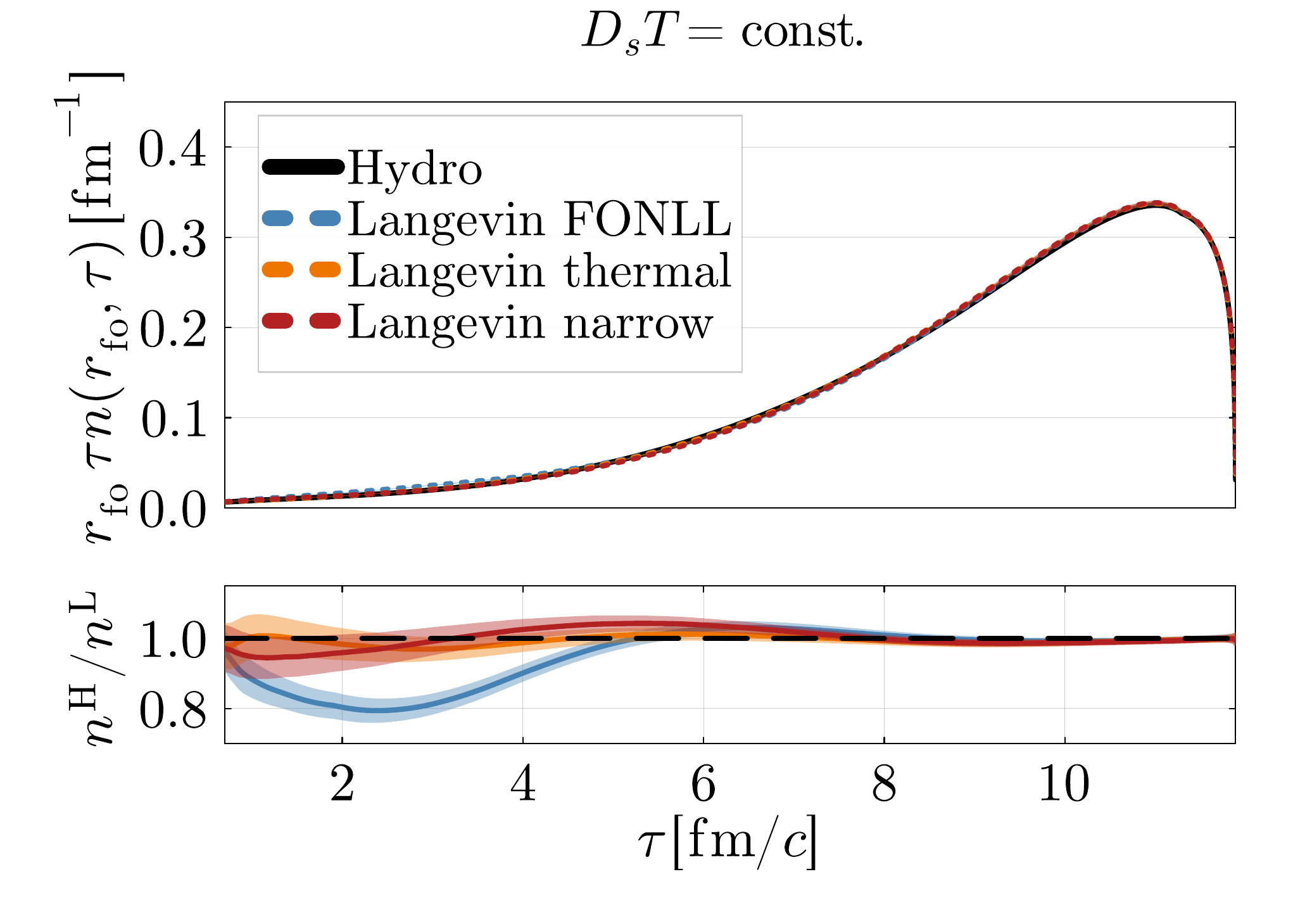}
\hfill
\includegraphics[width=0.48\textwidth]{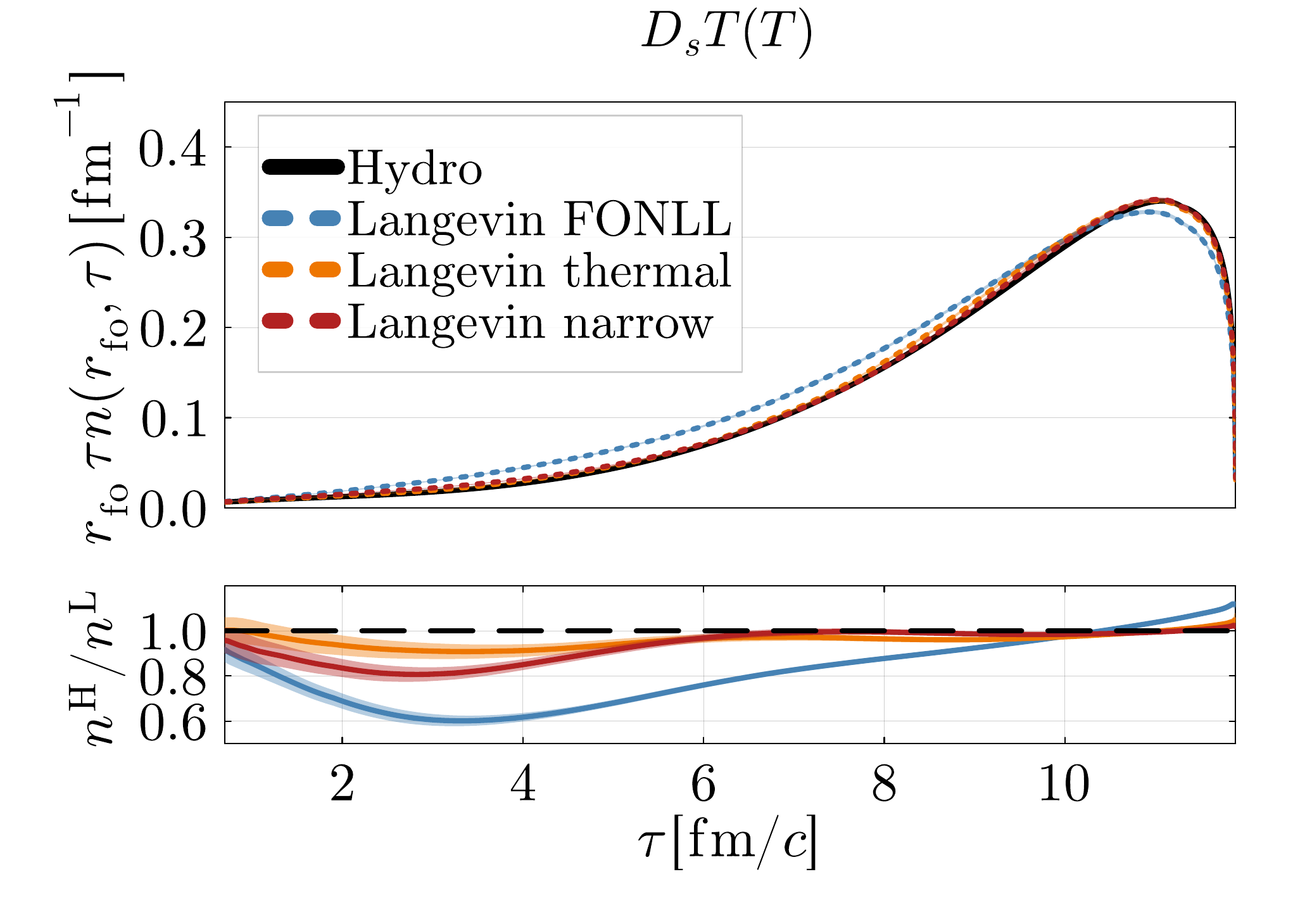}
\caption{Weighted density $r\tau\,n$ on the freeze-out contour. Hydrodynamic results are displayed in black; the dotted colored curves are the Langevin results from FONLL, local-thermal and narrow-Gaussian initial momentum distributions. Constant $\Ds T$ left, linear $\Ds T(T)$ right. Bottom panel: hydrodynamics-to-Langevin ratio $n^\mathrm{H}/n^\mathrm{L}$. Bands: $1\sigma$ statistical error of the Langevin runs, in the ratio combined with the scatter removed by the smoothing.}
\label{fig:appendix-freezeout-density-momentum-profile}
\end{figure*}

\Cref{fig:appendix-freezeout-density-momentum-profile} shows the weighted density $r_\mathrm{fo} \tau n(r_\mathrm{fo},\tau)$ along the freeze-out contour in the top panels and the hydrodynamics-to-Langevin ratio $n^\mathrm{H}/n^\mathrm{L}$ below. Black is hydrodynamics, the colored dotted lines are the Langevin runs. Left is constant $\Ds T$, right linear $\Ds T(T)$ prescription. As in \cref{fig:frozen-particle-number-physical}, the density on the surface is highest at late times. For constant $\Ds T$, the largest deviations are at early times, when only the dilute part freezes out. At later times, where most of the charge crosses the freeze-out surface, Langevin and hydrodynamic transport agree at the percent level. For linear $\Ds T(T)$, the deviations at early and intermediate times are on average larger, with the agreement improving at late times.

The Langevin runs also tell us how much the initial momentum distribution matters. For constant $\Ds T$ the three densities differ early on but reach percent-level agreement for $\tau\geq8$~fm/$c$. Where most of the charm freezes out, the density barely has memory of the momentum initialization. We read this as a possible indication of attractor behavior of the Langevin equation~\cite{Chen:2026chk}, and leave its investigation for future work. The latest freeze-out crossing occurs at the center of the QGP, so this will show mainly at low transverse momentum, as \cref{sec:freezeout-spectra} confirms. At higher $p_T$ differences remain. For the linear $\Ds T(T)$ prescription the picture is the same, but the curves do not collapse even at late times. The three starts differ only in their higher moments, so reproducing this requires their feedback on the first moment, as discussed in the main text.

\subsection{Accumulated diffusive corrections}\label{sec:first-moment-agreement}
\begin{figure}[!htbp]
\centering
\includegraphics[width=0.92\linewidth]{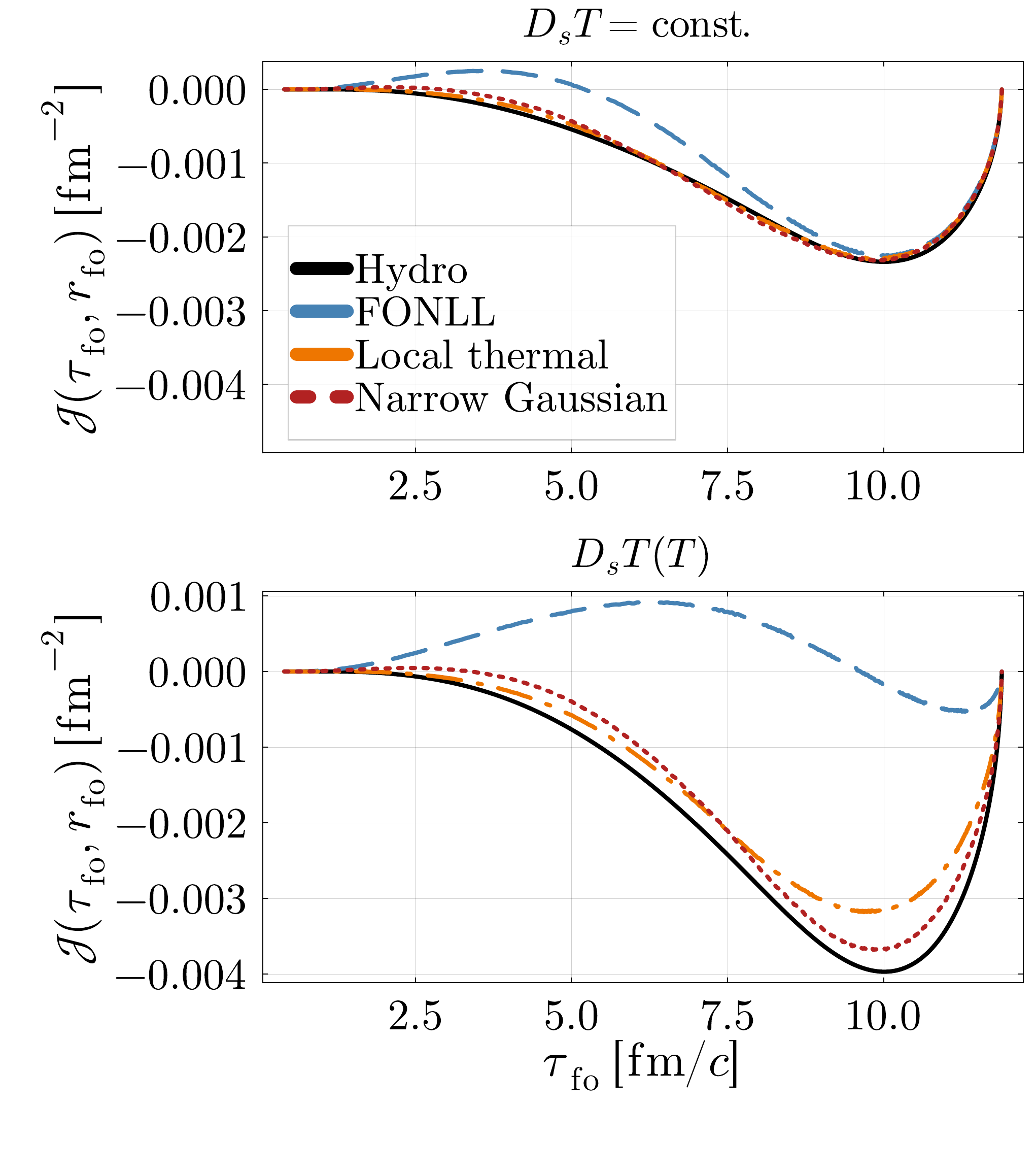}
\caption{Radial diffusion current integrated along the fluid trajectory until freeze-out. Top: constant $\Ds T$; bottom: linear $\Ds T(T)$. Black: hydrodynamics. Colored: Langevin from FONLL, local-thermal and narrow-Gaussian initial momenta.}
\label{fig:diffusion-integral}
\end{figure}
We consider a complementary quantity, the radial diffusion current accumulated along the fluid trajectory that ends at each freeze-out point $(\tau_\mathrm{fo},r_\mathrm{fo})$. The trajectory obeys
\begin{equation}
  \frac{dr}{d\tau} = v(r,\tau), \qquad r(\tau_\mathrm{fo}) = r_\mathrm{fo},
  \label{eq:characteristic-ode}
\end{equation}
with $v=u^r/u^\tau$, and the accumulated current is
\begin{equation}
\begin{aligned}
  \mathcal{J}(\tau_\mathrm{fo},r_\mathrm{fo})
  &= \int_{\tau_0}^{\tau_\mathrm{fo}} \nu^r\!\bigl(r(\tau),\tau\bigr)\,
    v\!\bigl(r(\tau),\tau\bigr)\,d\tau\\
  &= \int_{r(\tau_0)}^{r_\mathrm{fo}} \nu^r\,dr.
\end{aligned}
  \label{eq:diffusion-integral}
\end{equation}
\Cref{fig:diffusion-integral} shows it for hydrodynamics and for the Langevin runs from the three initial momentum distributions.
The diffusion current starts at zero in both hydrodynamics and Langevin, due to symmetry.
At early times the FONLL run and hydrodynamics disagree in sign: in Langevin the high-$p_T$ initial charm streams outward faster than the fluid. For constant $\Ds T$ the signs agree in every run for $\tau\gtrsim 5$~fm/$c$.
With the linear $\Ds T(T)$ the FONLL run keeps the opposite
sign on every freeze-out point between $\tau\approx4$ and $8$~fm/$c$. For the
other two initializations the signs agree with hydrodynamics except during the
first few fm/$c$, when both the hydrodynamic and Langevin currents are small.

Overall, the diffusion current accumulated in hydrodynamics is larger than in the
Langevin evolution, most visibly for the linear prescription with the FONLL start.
This does not mean that the Langevin ensemble is closer to equilibrium. Its current
builds up more slowly, because the high-momentum tail of the FONLL distribution
relaxes slowly. In fact, $\tau_{\rm rel}\equiv1/\eta_D \propto E_k$, i.e. the relaxation time grows with the heavy-quark energy in Langevin. Hydrodynamics does not capture this slow relaxation
of the high-momentum tail towards kinetic equilibrium.
\bibliographystyle{apsrev4-2}
\bibliography{refs}

\clearpage

\end{document}

%% file: style.tex
\PassOptionsToPackage{dvipsnames}{xcolor}

\usepackage{mathtools}
\usepackage{amsfonts}
\usepackage{mathrsfs}
\usepackage{bbm}
\usepackage{slashed}
\usepackage{xspace}
\usepackage{amssymb}
\usepackage{cuted}
\usepackage{siunitx}
\usepackage{xspace}
\usepackage[normalem]{ulem}
\usepackage{amsmath, amssymb}
\usepackage{mathtools}
\usepackage{amsmath}
\usepackage[utf8]{inputenc}
\usepackage{graphicx}
\graphicspath{{images/}}
\usepackage{cancel}
\usepackage{bbm}
\usepackage{bbold}
\usepackage{comment}
\usepackage{lineno}
\usepackage{dcolumn}
\usepackage{bm}
\usepackage{verbatim}
\usepackage[T1]{fontenc}
\usepackage{lipsum}
\usepackage{subcaption}
\usepackage{caption}
\usepackage[newcommands]{ragged2e}
\usepackage{graphicx,caption}
\usepackage{tensor}
\usepackage{mathtools}
\let\mathcal\relax
\DeclareMathAlphabet{\mathcal}{OMS}{cmsy}{m}{n}

\makeatletter
\AtBeginDocument{%
  \long\def\@makecaption#1#2{%
    \vskip\abovecaptionskip
    \begingroup
      \small
      \setlength{\parindent}{0pt}%
      \setlength{\rightskip}{0pt plus 1fil}%
      #1: #2\par
    \endgroup
    \vskip\belowcaptionskip}%
}
\makeatother

\usepackage{xcolor}
\usepackage{placeins}

\makeatletter
\@ifpackageloaded{hyperref}{%
    \hypersetup{%
        colorlinks=true,%
        linkcolor=RoyalBlue,%
        urlcolor=RoyalBlue,%
        citecolor=RoyalBlue,%
        hypertexnames=false%
    }%
}{%
    \usepackage[unicode=true,pdfencoding=auto,psdextra]{hyperref}%
    \hypersetup{%
        colorlinks=true,%
        linkcolor=RoyalBlue,%
        urlcolor=RoyalBlue,%
        citecolor=RoyalBlue,%
        hypertexnames=false%
    }%
}%
\makeatother

\usepackage{bookmark}

\usepackage[nameinlink]{cleveref}
\crefname{equation}{Eq.}{Eqs.}
\Crefname{equation}{Equation}{Equations}
\crefname{figure}{Fig.}{Figs.}
\Crefname{figure}{Figure}{Figures}
\crefname{table}{Table}{Tables}
\Crefname{table}{Table}{Tables}
\crefname{section}{Sec.}{Secs.}
\Crefname{section}{Section}{Sections}
\crefname{subsection}{Sec.}{Secs.}
\Crefname{subsection}{Section}{Sections}
\crefname{subsubsection}{Sec.}{Secs.}
\Crefname{subsubsection}{Section}{Sections}
\crefname{appendix}{Appendix}{Appendices}
\Crefname{appendix}{Appendix}{Appendices}
\crefname{subappendix}{Appendix}{Appendices}
\Crefname{subappendix}{Appendix}{Appendices}
\AtBeginDocument{%
}